\documentclass[aps,prx,reprint,superscriptaddress,longbibliography,floatfix]{revtex4-1}
\usepackage[T1]{fontenc}
\usepackage{lmodern}
\usepackage[utf8]{inputenc}
\usepackage{amsmath,amssymb,amsfonts,amsthm,bm,graphicx,booktabs,xcolor}
\usepackage[colorlinks=true,citecolor=blue,linkcolor=blue,urlcolor=blue]{hyperref}
\allowdisplaybreaks
\hypersetup{pdftitle={Optimizing Passive Optical Recycling For Gravitational-Wave Spectroscopy},pdfauthor={Kashif Ammar Yasir}}
\begin{document}
\title{Optimizing Passive Optical Recycling For Gravitational-Wave Spectroscopy}
\author{Kashif Ammar Yasir}
\email{kayasir@zjnu.edu.cn}
\affiliation{Department of Physics, Zhejiang Normal University, Jinhua 321004, China.}
\date{December 4, 2026}
\begin{abstract}
A resonant optical circuit can improve sensitivity to a short gravitational-wave signal while reducing the bandwidth available to other sources. We optimize passive, two-output recycling circuits for frequency and decay-time inference at fixed interferometer power, squeezed-source resources and added cavity length. Exact cancellation of an unused vacuum input is outperformed by freely chosen cavity widths within the tested families. In a historical Livingston model, seven added resonators totaling 528.8 m retain 93\% of an inspiral-volume proxy and improve local shape precision by a factor of 4.25 for a specified 3-kHz waveform. The gain remains 4.09 against a reference optimized for that same waveform and granted ideal frequency-dependent homodyne readout. A compact three-resonator circuit totaling 48 m gives a corresponding factor of 1.24. Reserved operating margin retains the inspiral requirement in all 256 sampled 2\% static-linewidth perturbations of each design. Gaussian-noise recovery reproduces the predicted frequency scatter, while a missing-mode test exposes the increased sensitivity to waveform bias. The results connect optical resource allocation, measured output correlations and waveform inference, and give concrete loss and calibration targets for a sideband prototype.
\end{abstract}
\maketitle
\section{Introduction}
The oscillations of a neutron-star merger remnant encode the response of matter at densities beyond terrestrial experiments. Their dominant gravitational-wave frequency correlates with stellar structure and the nuclear equation of state~\cite{bauswein}. Measuring the frequency, damping and spectral evolution therefore requires more than detecting excess power: it requires resolving a short signal at several kilohertz. Detector studies have identified this band as a distinct scientific target~\cite{martynov,ganapathy}. The same instrument must also retain sensitivity to the preceding inspiral, which supplies the masses and timing needed to interpret the remnant.

Quantum fluctuations constrain this joint measurement. Squeezed light redistributes optical uncertainty~\cite{caves}; observatory demonstrations of squeezing and light--mirror correlations show how these fluctuations can be controlled~\cite{geo,yu}. Frequency-dependent squeezing now improves LIGO sensitivity at low and high frequencies~\cite{fds,performance}. Additional resonators can reshape the response, but dissipation limits the improvement~\cite{miaoloss}. We ask how much waveform information an added circuit supplies once its length, losses and readout resources are included.

Input and output filtering, intracavity filtering and coherent feedback already provide several routes to enhanced sensitivity~\cite{buchen,wang,bottner}. Quantum expanders use intracavity parametric amplification to compensate for finite optical bandwidth~\cite{expander}. Amplitude filters and auxiliary-output measurements instead exploit passive spectral routing and measured correlations~\cite{corbitt,khalili}. These mechanisms establish the context for our study: a stationary passive return, supplied by one squeezed source and observed through two outputs. Our comparison asks whether exact cancellation of an unused vacuum field remains the best design rule when the complete waveform measurement is optimized at finite length and loss.

Free cavity widths outperform exact matching within the circuit families tested here. At 528.8 m of total added cavity length, a seven-resonator design gives a 4.25-fold local frequency--decay precision improvement over an inspiral-optimized squeezed reference, while retaining 93\% of its inspiral-volume proxy. Reoptimizing the no-return reference for the same 3-kHz waveform reduces the relative gain to 4.10. A favorable comparator with an independently optimal real homodyne angle at every frequency gives essentially the same result. These comparisons separate the benefit of the added circuit from an avoidable mismatch in the reference objective. Reserving this low-frequency margin preserves most of the gain under assigned static linewidth errors. Gaussian-noise recovery reproduces the predicted frequency scatter. The gain comes with reduced sensitivity outside the target band, making the result a choice about optical resources and the waveform to be measured. Derivations, numerical methods and supporting tests are provided in the Supplemental Material~\cite{methods}.

\begin{figure*}[t]
\centering\includegraphics[width=\textwidth]{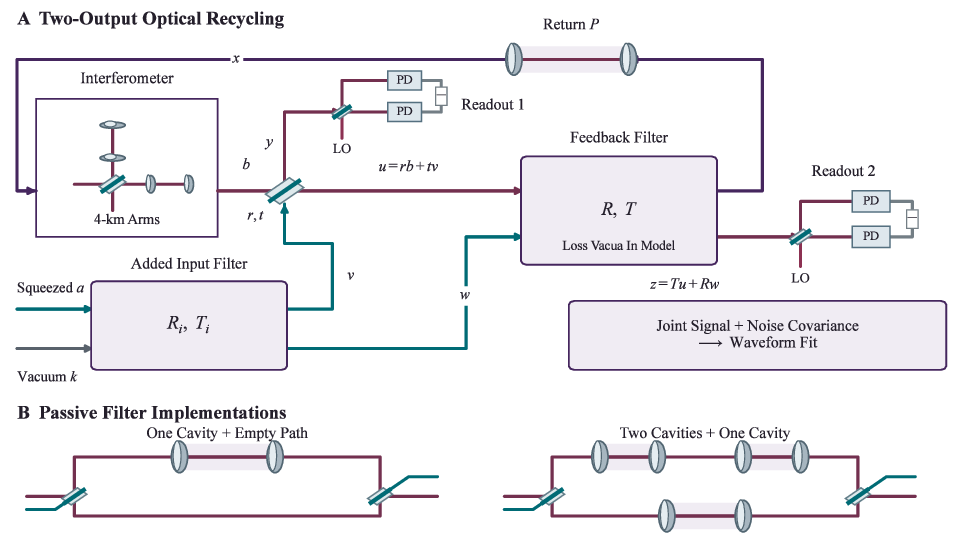}
\caption{\textbf{Two Measured Outputs Share One Squeezed Source.} (A) Functional optical ports of the stationary recycling circuit. The interferometer output $b$ mixes with prepared field $v$; $y$ is detected, while $u$ enters the feedback filter. Its separate outputs feed the return cavity $P$ and receiver 2. The added input filter transforms one squeezed field $a$ and vacuum input $k$ into distinct outputs $v,w$. The common 300-m source filter lies upstream of $a$ and is not shown. Balanced receivers require local oscillators (LO). (B) A filter uses one cavity and an empty path, or two cavities in one path and one in the other. With two filters and a return cavity, the circuits contain three or seven resonators. Mirror symbols represent reflection transfer functions; this is a port schematic, not an installation drawing.}
\label{fig:architecture}
\end{figure*}
\section{Passive Return And Single-Source Preparation}
Let the main interferometer have input and output quadratures $\boldsymbol{x}$ and $\boldsymbol{b}$, related by $\boldsymbol{b}=M\boldsymbol{x}+\boldsymbol{H}h+\boldsymbol{n}$. The strain is $h$, and $\boldsymbol{n}$ contains the plant's internal loss fields. An added beamsplitter with real amplitude coefficients $r$ and $t=\sqrt{1-r^2}$, a feedback filter $(R,T)$ and a return cavity $P$ give
\begin{align}
 \boldsymbol{u}&=r\boldsymbol{b}+t\boldsymbol{v},&
 \boldsymbol{y}&=t\boldsymbol{b}-r\boldsymbol{v},\nonumber\\
 \boldsymbol{x}&=P(R\boldsymbol{u}+T\boldsymbol{w}),&
 \boldsymbol{z}&=T\boldsymbol{u}+R\boldsymbol{w}.
 \label{eq:ports}
\end{align}
Both escape fields, $\boldsymbol{y}$ and $\boldsymbol{z}$, are measured by balanced homodyne receivers~\cite{fritschel}. The optical settings remain fixed during the observation, so a measurement uses one stationary response without a merger-time forecast or switching interval.

Solving the return connection makes the physical mechanism explicit. With $W=(I-rMPR)^{-1}$, the interferometer output is
\begin{equation}
 \boldsymbol{b}=W\!\left[\boldsymbol{H}h+\boldsymbol{n}
       +MP(tR\boldsymbol{v}+T\boldsymbol{w})\right]
 \label{eq:closedloop}
\end{equation}
in the lossless added circuit. The loop reshapes the signal response through $W\boldsymbol{H}$ and also reshapes the fluctuations entering the interferometer. A larger response alone therefore need not improve sensitivity. Each omitted loss port is restored as an independent field in the numerical calculation.

Fig.~\ref{fig:architecture} separates the two physical operations. Coherent return changes the interferometer response before detection. Joint processing then uses the signal and correlations in the two recorded fields. The input filter prepares $\boldsymbol{v}=-R_i\boldsymbol{a}+T_i\boldsymbol{k}$ and $\boldsymbol{w}=T_i\boldsymbol{a}-R_i\boldsymbol{k}$ from one squeezed field $\boldsymbol{a}$ and one ordinary vacuum $\boldsymbol{k}$. In the lossless limit, the coefficient of the unused vacuum in the drive is $P(tRT_i-TR_i)$. It vanishes when
\begin{equation}
 tRT_i=TR_i.\label{eq:matching}
\end{equation}
The source is not copied into two independent squeezed inputs. A passive transformation distributes one source between the two paths. Absorption, scattering and detection losses introduce additional vacuum fields that Eq.~\eqref{eq:matching} does not cancel.

An exact first-order match requires one cavity in each filter and one in the return, giving three added resonators. A higher-order construction uses three cavities per filter and one in the return. Its feedback reflection has a cubic low-frequency zero; a positive-width input triplet cancels the unused vacuum. The Supplemental Material derives the passive filters and both exact source matches.

Higher-order suppression of the low-frequency return requires more lossy storage. In the seven-resonator circuit, each balanced two-path filter has two cavities in one arm and one in the other. Their linewidths set the return fraction and spectral phase; the input filter distributes squeezed fluctuations between the incident ports using one source. Amplitude-filter experiments demonstrate relevant components~\cite{komori,mcculler}, although the complete network loss remains to be measured. We compare the exact matches with a seven-resonator family whose widths vary freely, keeping the ports and source resources fixed. This tests whether exact vacuum cancellation improves the complete waveform measurement.

\section{Waveform Information At Fixed Optical Resources}
The calculation uses public historical Livingston inputs: 3995-m arms, 257.2-kW circulating arm power and a fixed 300-m source filter. The signal-recycling detuning is set to zero, and the original arm geometry and circulating power are retained. Source strength and angle, both homodyne angles and the added optical parameters are optimized within stated bounds. A generic classical strain-noise budget is shared by proposal and reference. These inputs define a reproducible historical model rather than a measured current-detector spectrum. The reference has no added return circuit and is optimized for the inspiral integral. It defines a common normalization for all resource curves. A separate comparison below retunes this reference for the target waveform and tests an idealized frequency-dependent readout.

For the two measured currents, let $N_y$ denote their quantum-noise spectral matrix and $\boldsymbol{d}$ their strain response. The minimum quantum strain spectrum is
\begin{equation}
 S_h^{\rm q}=(\boldsymbol{d}^{\dagger}N_y^{-1}\boldsymbol{d})^{-1}.
 \label{eq:readout}
\end{equation}
The role of the second current can be stated without choosing a filter family. Write the current covariance as $N_y=(N_{jk})$ and the signal response as $(d_1,d_2)^T$. For positive-definite $N_y$, block inversion gives
\begin{align}
 \boldsymbol d^\dagger N_y^{-1}\boldsymbol d
 &=\frac{|d_1|^2}{N_{11}}+\frac{|d_{2|1}|^2}{N_{2|1}},\label{eq:conditionalinfo}\\
 d_{2|1}&=d_2-N_{21}d_1/N_{11},\nonumber\\
 N_{2|1}&=N_{22}-|N_{21}|^2/N_{11}.\nonumber
\end{align}
The second term is the information remaining in current 2 after subtracting its noise-correlated part predicted from current 1. It is nonnegative and vanishes only when the corresponding residual signal vanishes. This familiar conditional-covariance identity explains why measuring an escape port can help even when that current has poor standalone strain sensitivity. It also specifies what a bench cross-spectrum measurement must establish. It is an information gain from an additional measured field, with its detector loss included.

All independent loss inputs and their correlations between outputs enter $N_y$. Offline frequency-dependent weights attain Eq.~\eqref{eq:readout} within the stationary linear model. They combine both currents with unit strain response, including their cross-spectrum. This is a classical estimator for already measured records, not a second optical amplifier. Correlations can reduce its variance, but cannot replace information lost into inaccessible fields~\cite{clerk,miaoloss}. Real-time control requires a separate causal filter design.

We quantify the low-frequency cost by $\mathcal V=(I/I_0)^{3/2}$, where $I=\int_{20\,\mathrm{Hz}}^{1570\,\mathrm{Hz}}f^{-7/3}/S_h(f)\,\mathrm{d}f$ and $I_0$ is the optimized squeezed reference. The associated range ratio is $\mathcal V^{1/3}$. For the high-frequency measurement we use a damped sinusoid with a 0.5-ms rise, nominal frequency 3 kHz and decay time 10 ms. After eliminating amplitude and phase, the frequency--decay Fisher matrix is $J$. The precision measure
\begin{equation}
 \mathcal G=\sqrt{\lambda_{\min}(J,J_0)}\label{eq:gain}
\end{equation}
uses the smallest generalized eigenvalue relative to the reference. Thus an improvement in one parameter cannot conceal deterioration in the other. The signal amplitude is held fixed between configurations. Equivalently, $J\succeq\mathcal G^2J_0$: every local direction in the two-dimensional shape space gains at least this much Fisher information after the nuisance amplitudes are fitted. This criterion prevents a sharp frequency estimate from concealing a poor decay-time estimate. It also distinguishes parameter precision from the height of a narrow sensitivity peak.

\begin{figure*}[t]
\centering\includegraphics[width=\textwidth]{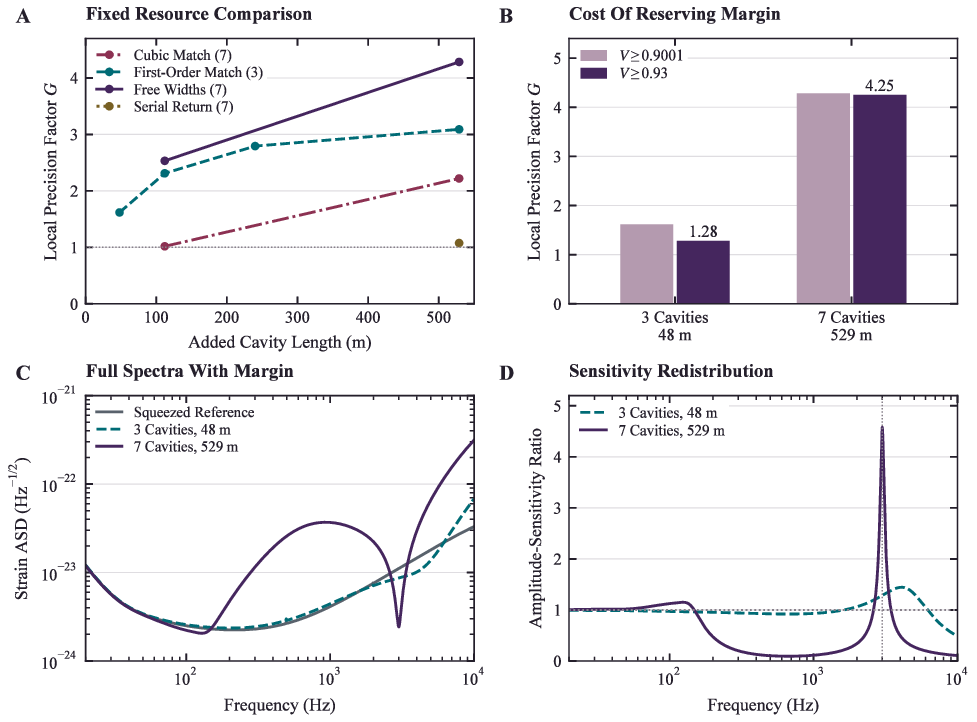}
\caption{\textbf{Precision Gains Have Resource And Spectral Costs.} (A) Local precision factor $\mathcal G$ for the original $\mathcal V\geq0.9001$ designs. Lines connect computed points. At equal added length, free widths outperform the tested exact matches. The serial comparator has two independent linewidth groups. (B) Requiring $\mathcal V\geq0.93$ reduces the compact gain but preserves most of the seven-cavity gain. (C) Total strain amplitude spectral density (ASD) of the new margin designs and the optimized squeezed reference. (D) Corresponding amplitude-sensitivity ratios; values below one are losses. The strong intermediate-frequency penalty remains visible. The nominal gains in (B) characterize the specified waveform, not all source populations. The fixed 300-m source filter is common and additional to the plotted lengths.}
\label{fig:resources}
\end{figure*}

At each length budget, the total added length is divided equally between the resonators, each assigned 19-ppm round-trip loss. The two prepared-input paths and return path each incur 0.2\% propagation loss; both detector efficiencies are 92\%. Fig.~\ref{fig:resources}A shows the resulting resource comparison. At 528.8 m total added length and $\mathcal V\geq0.9001$, the cubic match gives $\mathcal G=2.22$, the first-order match gives 3.09 and freely chosen seven-cavity widths give 4.28. A restricted seven-cavity serial return gives 1.08. Three 16-m cavities give 1.62 with only 48 m of added length. The common source filter is additional to these lengths. For round-trip power loss $\epsilon_{\rm rt}$ and cavity length $L_c$, the loss half-width in hertz is $c\epsilon_{\rm rt}/(8\pi L_c)$. Splitting a fixed length among more cavities therefore increases each cavity's loss rate. This is why comparison at a common assigned linewidth, without accounting for length, can favor a more elaborate network artificially~\cite{evans}.

The comparison is restricted to the specified circuit families and common squeezed reference. Other input filters, detuned interferometers and Gaussian receivers remain relevant alternatives~\cite{kimble,danilishin,ding}. The serial comparator has only two independent linewidth groups, and the local searches sometimes reach the linewidth or reflectivity bounds. Equal total optical length also leaves different cavity counts and requirements for locking and vacuum hardware. Within these limits, the higher-order reflection zero does not maximize waveform precision at fixed length and loss.

\section{Operating Margin And Waveform Recovery}
Designs optimized directly against $\mathcal V=0.90$ have little room for implementation errors. We therefore reoptimize the 48-m and 528.8-m circuits with a nominal requirement $\mathcal V\geq0.93$, before generating any linewidth perturbations. The optical lengths, assigned losses and source bounds remain unchanged. The compact gain falls from about 1.62 to 1.283, whereas the larger circuit retains 4.251. The gain-factor reduction is about 21\% for the compact design but less than 1\% for the larger design. Available storage length thus affects both nominal precision and the cost of reserving operating margin. Its range ratio is 0.9761, corresponding to a 2.4\% range penalty relative to the squeezed reference. Fig.~\ref{fig:resources}, C and D, shows the complete spectra, including the frequencies at which either design is worse. The larger circuit trades substantial intermediate-frequency sensitivity for a narrow enhancement near 3 kHz; the inspiral integral does not constrain every part of the spectrum. Other source classes would require additional broadband objectives.

Each physical cavity linewidth is next multiplied by an independent mean-one lognormal factor. We evaluate 256 scrambled Sobol points for each assigned logarithmic scatter, leaving resonance centres, optical lengths, squeezing and homodyne angles fixed. The digital combiner is recalibrated for each static realization. At 2\% scatter, the original compact and large designs meet $\mathcal V\geq0.90$ in only 134 and 121 points, respectively. Both designs with reserved margin meet it in all 256 points. Their fifth-percentile gains are 1.270 and 3.800; the minimum volume proxies are 0.9276 and 0.9177.

\begin{figure*}[t]
\centering\includegraphics[width=\textwidth]{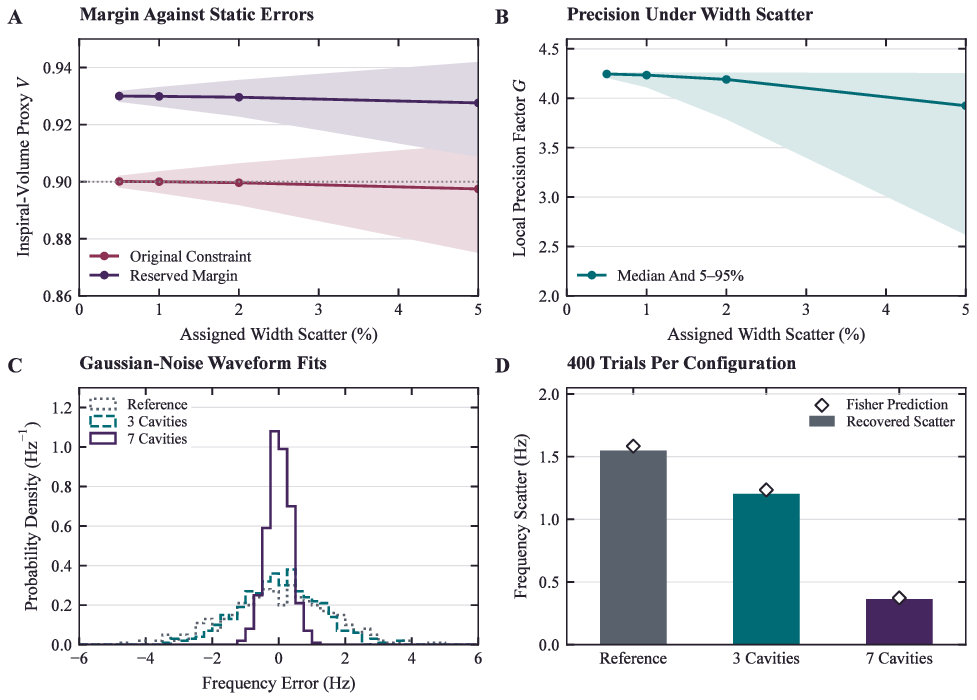}
\caption{\textbf{Reserved Margin And Waveform Recovery Test The Nominal Gain.} (A) Inspiral-volume proxy of the seven-cavity design under assigned mean-one lognormal linewidth scatter, before and after reserving margin. Lines show medians and shading the fifth to ninety-fifth percentiles of 256 scrambled Sobol samples at each setting. (B) Local precision factor of the margin design under the same perturbations; its fifth percentile is 3.80 at 2\% scatter. Digital weights are recalibrated for each static realization. (C) Frequency errors from 400 Gaussian-noise fits per configuration at fixed injected amplitude (reference signal-to-noise ratio 20). (D) Recovered standard deviations compared with local Fisher predictions. Nominal 95\% joint Wald regions cover 92.8--93.3\% of trials; agreement in scatter does not establish calibrated interval coverage.}
\label{fig:margin}
\end{figure*}

At 5\% scatter, the larger design fails the volume requirement in four points and its fifth-percentile gain falls to 2.63. The reserved margin therefore tolerates modest static errors but not every tested perturbation (Fig.~\ref{fig:margin}). These fractions describe the assigned static distribution. Sobol points are not independent hardware trials, so a binomial reliability claim would be inappropriate. The calculation also assumes a recalibrated combiner; it does not establish tolerance to untracked fluctuations or lock loss.

We test the two margin-design spectra with 400 Gaussian-noise waveform recoveries per configuration, using the same injected amplitude as a reference signal-to-noise ratio of 20. The reference, compact and large circuits give frequency scatters of 1.548, 1.203 and 0.363 Hz, respectively, compared with Fisher predictions of 1.584, 1.234 and 0.372 Hz. All 1,200 fits converge after a secondary optimizer is used when necessary. The empirical frequency-precision ratio for the large design is 4.26, corresponding to a 76.5\% reduction in frequency standard deviation at the same injected strain. This gain describes frequency estimation for the specified signal model, rather than the number of detected events. Nominal joint 95\% Wald regions cover only 92.8--93.3\% of the trials. The recovery test supports the predicted scatter, but also shows that these local regions should not be presented as calibrated 95\% intervals.

\section{A Reference Optimized For The Same Waveform}
An inspiral-optimized reference may be unnecessarily weak for a particular kilohertz signal. We therefore repeat the reference optimization with the same frequency--decay objective used for the added circuits. The interferometer, 300-m source filter, source-strength bound, injection loss, detector efficiency and classical strain floor remain fixed. The no-return reference first varies its constant homodyne angle, input squeeze angle and generated squeezing, subject to $\mathcal V\geq0.93$ relative to the original normalization.

Eight starts give a best feasible local precision factor 1.0380 relative to the original reference. The resulting angles are 1.56760 and 0.00268546 rad, with 15.4898 dB generated squeezing. We then grant the reference an independently optimal real homodyne angle at every frequency, with no filter-loss or implementation charge. Optimizing its common squeeze angle and strength gives 1.03815 and $\mathcal V=1.06582$. This favorable relaxation is a comparison tool rather than a demonstrated optical receiver. It keeps the historical input filter fixed and does not optimize all possible Gaussian measurements.

The proposal settings remain frozen in both comparisons. We recompute the smallest generalized eigenvalue of their shape Fisher matrix relative to each newly optimized reference matrix, rather than dividing two previously reported scalar gains. On a 0.25-Hz target-band grid, the compact circuit gives precision factors 1.23584 and 1.23567; the seven-resonator circuit gives 4.09534 and 4.09479 (Table~\ref{tab:references}). Thus the targeted gain survives optimization of the reference's readout and squeezing for the same signal. The relaxed reference has the larger inspiral-volume proxy: the circuit still trades broadband capability for targeted spectroscopy. Equality of the imposed minimum volume is not equality of the achieved volume. A global comparison would require a wider set of optical architectures, technical-noise models and source objectives.

\begin{table}[t]
\caption{Local shape-precision factor relative to each no-return reference. The proposal settings have $\mathcal V\simeq0.93$ relative to the original inspiral reference; the added lengths are 48.0 and 528.8 m. The relaxed comparator is granted a freely chosen real readout angle at each frequency. All rows use the same injected waveform and source-strength cap.}
\label{tab:references}
\begin{ruledtabular}\begin{tabular}{p{.49\columnwidth}rr}
Reference&3 Cavities&7 Cavities\\\hline
Inspiral optimized&1.28282&4.25101\\
Target optimized, fixed angle&1.23584&4.09534\\
Target optimized, relaxed readout&1.23567&4.09479
\end{tabular}\end{ruledtabular}
\end{table}

\section{Bandwidth And The Role Of Both Readouts}
The single-waveform objective is useful for isolating the optical mechanism, but does not describe a remnant population. A separate optimization over 2.5--3.5 kHz gives minimum sampled precision factors of 1.946 and 2.099 for the three- and seven-cavity families at 528.8 m. The designs are trained at five frequencies with 10-ms decay and then evaluated on a 25-Hz grid with decay times of 5, 10 and 20 ms. Adding the cosine and sine amplitudes of two fixed-frequency secondary modes as nuisances changes the minima to 1.943 and 2.095. The secondary frequencies and decay times remain fixed in this test. These band designs use the original volume constraint and are distinct from the operating-margin designs. Their smaller minimum gains quantify the price of uncertainty in the signal frequency. A circuit selected for an unknown remnant population should use such a band objective, or an explicitly weighted population, rather than the largest single-waveform gain.

\begin{figure*}[t]
\centering\includegraphics[width=\textwidth]{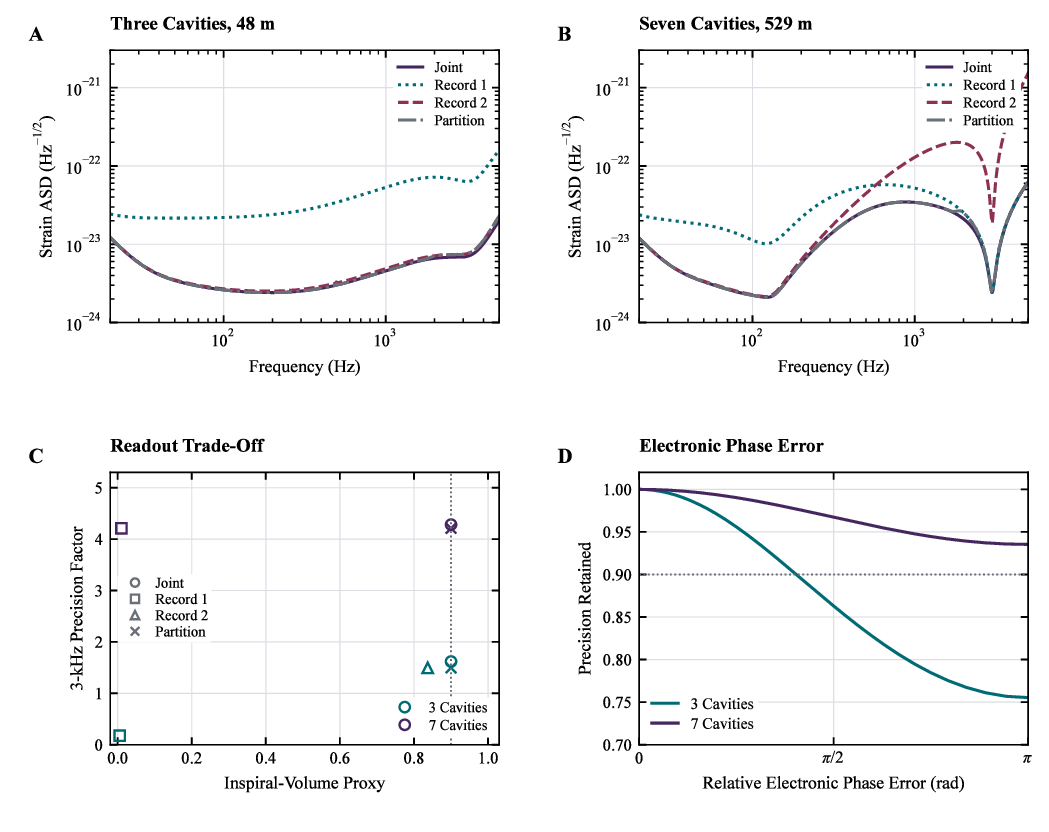}
\caption{\textbf{Both Readouts Are Needed For The Combined Science Objective.} (A,B) Total strain spectra for the original three- and seven-cavity designs with joint readout, either current alone, and a frequency-partitioned estimator. Optical settings remain fixed; discarding a current changes only the data used. The partition retains joint weights below 1570 Hz and selects the better single current above 2000 Hz, with a smooth transition. (C) The corresponding inspiral-volume proxies and 3-kHz precision factors. The dotted line marks $\mathcal V=0.90$. A high single-current spectroscopy gain does not ensure adequate inspiral sensitivity. (D) Precision retained under a constant relative electronic phase offset with frozen combining weights, using the actual signal response and the worse sign of the offset. The dotted line marks 90\% retention. These tests use the original $\mathcal V\simeq0.9001$ designs and the inspiral-optimized reference, rather than the margin designs or target-optimized references.}
\label{fig:readoutablation}
\end{figure*}
\subsection{Different Records Serve Different Frequency Bands}
Equation~\eqref{eq:conditionalinfo} explains the benefit of the second current at each frequency. Figure~\ref{fig:readoutablation} tests its role in the complete science objective by retaining or discarding recorded currents while leaving the optical network fixed. These tests use the original $\mathcal V\simeq0.9001$ designs. In the large circuit, record 1 alone gives a local precision factor of 4.211, close to the joint value 4.284, but reduces the inspiral-volume proxy to 0.01026. Record 2 alone restores $\mathcal V=0.8487$ while giving a precision factor of only 0.516. Neither individual record satisfies the original joint objective. The second detector is therefore valuable even when its standalone kilohertz precision is poor.

The compact circuit assigns the bands differently. Record 2 supplies most of the target-waveform information, with $\mathcal G=1.495$ and $\mathcal V=0.8371$, compared with the joint values 1.618 and 0.9001. Record 1 alone has $\mathcal G=0.174$ and $\mathcal V=0.005565$. Thus the source and return topology determine which output is useful; the current labels do not represent universal low- and high-frequency channels. Both receivers and their measured cross-spectrum remain part of the resource budget.

A frequency-partitioned estimator gives a useful intermediate test. It retains the optimal two-record weights below 1570 Hz and smoothly selects the better individual current between 1570 and 2000 Hz. Above 2000 Hz it uses only that current. The inspiral proxy is unchanged by construction, while the target precision becomes 1.495 for the compact circuit and 4.211 for the large circuit. These values retain 92.4\% and 98.3\% of the respective optimal joint gains. The large circuit's kilohertz benefit is therefore largely present in one measured output; joint readout is needed principally to recover the accompanying low-frequency objective. This also provides a direct test with stored records, without altering any optical connection.

\subsection{Electronic Phase Calibration}
Figure~\ref{fig:readoutablation}D applies a constant relative phase error to one detected current while keeping the nominal combining weights fixed. The actual signal response and noise are recomputed, and the less favorable of the positive and negative phase offsets is shown. The compact design reaches 90\% of its nominal precision at about 1.269 rad. The large design stays above 93\% throughout the tested interval $0\leq|\phi|\leq\pi$. This difference is consistent with the stronger dominance of one current in its kilohertz band. These are sensitivity tests of detected electronic records. Waveform calibration requires the correct complex response, and optical local-oscillator fluctuations require a separate quadrature-noise calculation.

\section{Recovery, Displacement Noise And Waveform Accuracy}
\begin{figure*}[t]
\centering\includegraphics[width=\textwidth]{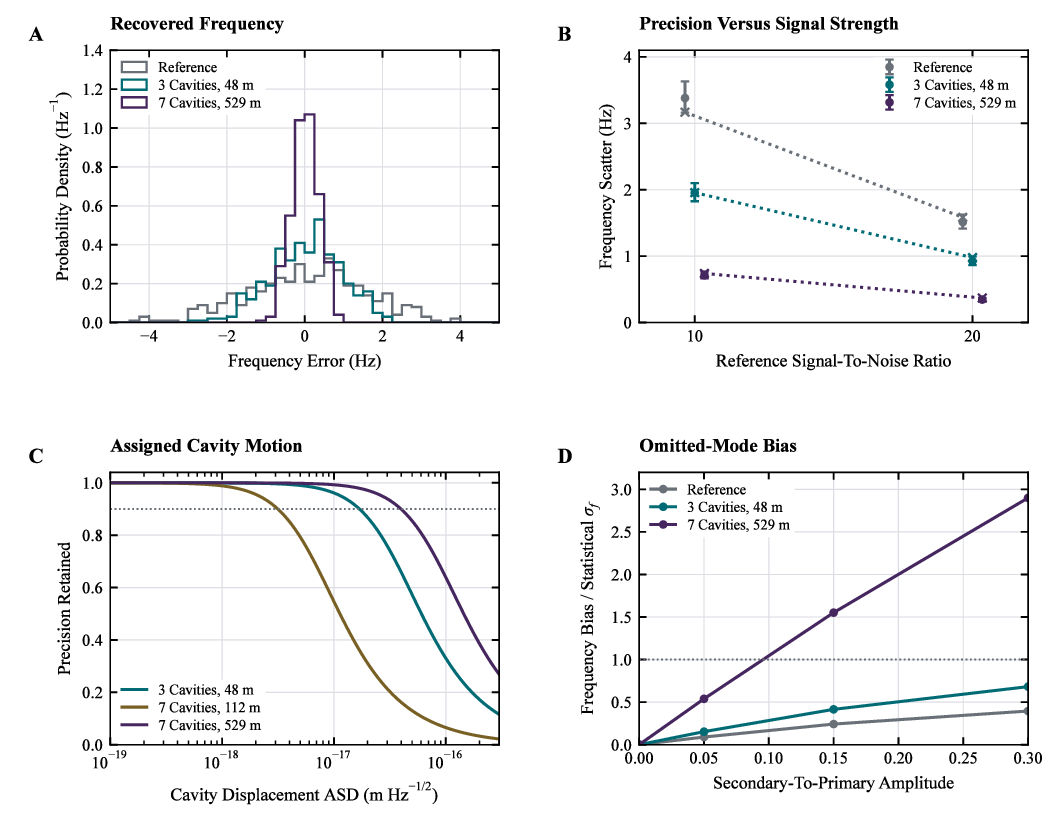}
\caption{\textbf{Recovery Tests And Physical Error Budgets Qualify The Precision Gain.} (A) Frequency-error distributions for 400 trials per configuration at reference signal-to-noise ratio 20. (B) Recovered frequency scatter (circles) and Fisher predictions (crosses, dotted lines) at two injected amplitudes. Error bars give 95\% normal-sample intervals for the scatter; the points are slightly offset horizontally for legibility. All trial outcomes are retained. (C) Precision retained under independent flat cavity-displacement noise, with 1 mW assigned incident residual carrier per cavity and frozen digital weights. The dotted line marks 90\% retention. (D) Absolute frequency bias from a noiseless two-mode injection fitted with one mode, divided by the nominal statistical uncertainty at reference signal-to-noise ratio 20. The secondary mode is at 3080 Hz, with 6-ms decay and phase 0.7 rad. The dotted line marks bias equal to one statistical standard deviation. All panels concern the original designs, before reserving the margin used in Fig.~\ref{fig:margin}.}
\label{fig:inferencecosts}
\end{figure*}
\subsection{Recovery At Two Signal Strengths}
The margin-design recoveries in Fig.~\ref{fig:margin} test the proposed operating points at one injected amplitude. Figure~\ref{fig:inferencecosts}, A and B, tests the original $\mathcal V\simeq0.9001$ designs at reference signal-to-noise ratios 10 and 20. Each configuration uses 400 trials at each amplitude. At reference signal-to-noise ratio 10, the recovered frequency scatters are 3.380, 1.954 and 0.713 Hz for the reference, compact circuit and large circuit. At 20, they are 1.513, 0.924 and 0.346 Hz. The decrease is consistent with the approximate inverse-amplitude scaling of local statistical errors. The smaller compact-circuit scatter here reflects its less restrictive volume constraint; it should not be substituted for the margin-design result in Fig.~\ref{fig:margin}.

The reported ensembles retain every trial, including fits whose optimizer did not report convergence; the success counts range from 394 to 397 out of 400. The error bars quantify uncertainty in the estimated scatter under a normal-sample approximation. Together with the imperfect Wald coverage reported above, these checks distinguish a narrower sampling distribution from a fully calibrated interval for an individual event. The injected noise and likelihood share the same optical spectrum, so the comparison tests nonlinear waveform recovery within that spectrum.

\subsection{Motion Of The Added Cavities}
Residual carrier light converts cavity displacement into sideband noise. Let $K_j(f)$ be the strain response to motion of cavity $j$, including its carrier amplitude, homodyne projection and fixed digital weights. For displacement cross-spectral matrix $S_L$, the added strain spectrum is
\begin{equation}
 S_h^{\rm add}(f)=\boldsymbol K(f)S_L(f)\boldsymbol K^{\dagger}(f).
 \label{eq:motion}
\end{equation}
The isolated resonant-cavity response and its normalization are derived in the Supplemental Material. The retained precision in this test is $\sqrt{\lambda_{\min}(J_{\rm noisy},J_{\rm nominal})}$, comparing the two shape-information matrices at the same optical settings. Figure~\ref{fig:inferencecosts}C assigns 1 mW incident residual carrier to each cavity and independent, equal, flat displacement spectra. At the original optical settings, retaining 90\% of nominal shape precision requires displacement ASDs below approximately $1.69\times10^{-17}$ m\,$\mathrm{Hz}^{-1/2}$ for the 48-m circuit and $3.98\times10^{-17}$ m\,$\mathrm{Hz}^{-1/2}$ for the 528.8-m circuit. The seven-cavity design compressed into 112 m requires $3.15\times10^{-18}$ m\,$\mathrm{Hz}^{-1/2}$ under the same prescription.

The compactness of a circuit therefore affects its disturbance budget as well as its optical loss. In this linear model $K_j$ scales with the square root of the assigned carrier power, so a common increase in carrier power tightens the displacement-ASD budget by the inverse square root of that increase. The plotted thresholds concern target-waveform precision with frozen readout weights and assigned local resonant carriers. They do not reimpose the inspiral-volume constraint after adding motion. Measured carrier powers and displacement cross-spectra can be inserted into Eq.~\eqref{eq:motion} to replace these assumptions, including frequency dependence and correlations between cavities.

\subsection{Waveform Bias Can Exceed The Statistical Error}
Improved precision makes waveform error more consequential. Figure~\ref{fig:inferencecosts}D injects an additional 3080-Hz component with 6-ms decay and phase 0.7 rad, then fits a single mode without noise. At secondary-to-primary amplitude 0.15, the original large circuit gives a $-0.573$-Hz frequency bias and a $-0.641$-ms decay-time bias. Their magnitudes are about 1.55 and 2.76 times its nominal statistical uncertainties at reference signal-to-noise ratio 20. The biases persist as statistical noise is reduced. A smaller fitted variance can therefore coexist with a less accurate inference if the waveform model omits a resolved component.

This test and the secondary-mode nuisance calculation address different questions. The latter includes additional amplitudes in the model and asks how much information remains; the noiseless test omits an injected component and measures the resulting bias. Actual remnants have evolving, correlated spectral components~\cite{soultanis}. The optical gain is useful when the waveform family resolves the information that the improved detector supplies. It cannot by itself establish a more accurate equation-of-state measurement.

\section{Experimental Tests And Detector Integration}
A prototype can test the circuit using calibrated sideband injections. Measuring the transfer functions, losses and both output cross-spectra allows separate checks of source matching and Eq.~\eqref{eq:readout}. Excluding each recorded current in turn tests the value of joint readout without changing the optics. Comparing matched and freely chosen widths at the same measured losses then tests the main design result. A scaled optical experiment reduces the required length: multiplying optical linewidths and signal frequencies by the same factor preserves the dimensionless ratios. Moving the target from 3 to 100 kHz, for example, scales 75.55-m resonators to about 2.27 m at fixed round-trip loss.

The scaled experiment tests the optics; it does not reproduce LIGO suspension dynamics or carrier controls. An installation assessment also needs transfer functions for carrier leakage, path motion, spatial modes and local-oscillator noise. The displacement budgets in Fig.~\ref{fig:inferencecosts}C identify the transfer functions and carrier levels that a prototype must measure; they apply to the original designs. The passive optical stability bound excludes carrier-dependent optical springs and the coupled observatory control loops.

\section{Discussion And Conclusion}
The available auxiliary length determines both the attainable precision and the cost of reserving operating margin. With little length, the compact circuit offers a smaller gain that falls substantially when margin is imposed. With more length, free cavity widths retain a larger gain under the tested static errors. A prototype noise budget can establish whether this margin also accommodates technical disturbances. The same optimization can be applied to other passive resonant sensors when the signal, noise covariance and resource limits are known: optimize the information in the measured outputs, rather than cancellation of one unwanted field alone. Here that distinction changes the preferred circuit for gravitational-wave spectroscopy.

The readout and error-budget tests make the implementation requirements explicit. Both recorded currents are needed to meet the joint inspiral and spectroscopy objective, even when one current carries nearly all of the kilohertz information. Assigned cavity motion sets a measurable carrier-dependent noise budget, while omitted waveform components can produce biases larger than the improved statistical errors. These tests connect the information gain to the optical and waveform measurements required to use it.

The main design lesson is quantitative: exact cancellation of the unused vacuum input is not, by itself, the objective that maximizes waveform information. Finite storage length, optical loss, the covariance of both measured outputs and an explicit broadband requirement change the preferred cavity widths. The 4.09-fold result against target-optimized references is conditional on the specified signal and historical plant; the broader 2.5--3.5-kHz study provides the relevant comparison when the remnant frequency is less well known. The proposed sideband tests can determine whether measured losses and disturbance couplings leave this optical advantage available for detector integration.

\section*{Data Availability}
\begin{samepage}
The code and data supporting this study will be provided by the corresponding author upon reasonable request.
\end{samepage}

\end{document}


\title{Supplemental Material: Optimizing Passive Optical Recycling For Gravitational-Wave Spectroscopy}
\author{Kashif Ammar Yasir}
\email{kayasir@zjnu.edu.cn}
\affiliation{Department of Physics, Zhejiang Normal University, Jinhua 321004, China.}
\date{December 4, 2026}
\makeatletter
\bibcite{bauswein}{{1}{}{{}}{{}}}
\bibcite{martynov}{{2}{}{{}}{{}}}
\bibcite{ganapathy}{{3}{}{{}}{{}}}
\bibcite{caves}{{4}{}{{}}{{}}}
\bibcite{geo}{{5}{}{{}}{{}}}
\bibcite{yu}{{6}{}{{}}{{}}}
\bibcite{fds}{{7}{}{{}}{{}}}
\bibcite{performance}{{8}{}{{}}{{}}}
\bibcite{miaoloss}{{9}{}{{}}{{}}}
\bibcite{buchen}{{10}{}{{}}{{}}}
\bibcite{wang}{{11}{}{{}}{{}}}
\bibcite{bottner}{{12}{}{{}}{{}}}
\bibcite{expander}{{13}{}{{}}{{}}}
\bibcite{corbitt}{{14}{}{{}}{{}}}
\bibcite{khalili}{{15}{}{{}}{{}}}
\bibcite{methods}{{16}{}{{}}{{}}}
\bibcite{fritschel}{{17}{}{{}}{{}}}
\bibcite{komori}{{18}{}{{}}{{}}}
\bibcite{mcculler}{{19}{}{{}}{{}}}
\bibcite{clerk}{{20}{}{{}}{{}}}
\bibcite{evans}{{21}{}{{}}{{}}}
\bibcite{kimble}{{22}{}{{}}{{}}}
\bibcite{danilishin}{{23}{}{{}}{{}}}
\bibcite{ding}{{24}{}{{}}{{}}}
\bibcite{soultanis}{{25}{}{{}}{{}}}
\bibcite{ligoparams}{{26}{}{{}}{{}}}
\bibcite{cutler}{{27}{}{{}}{{}}}
\bibcite{twin}{{28}{}{{}}{{}}}

\makeatother
\maketitle

\noindent Materials and methods; optical model and source matching; resource and bandwidth comparisons; loss, calibration and waveform-recovery tests; Figs. S1--S6; Tables S1--S4. References use the numbering of the main manuscript.
\section{Materials And Methods}

\subsection{Historical Plant And Reference Spectrum}
The optical plant is evaluated with the GWINC 0.6.2 optical-noise model and the historical Livingston parameter set L1\_0514\_FC7000 associated with LIGO-T2300439-v1~\cite{ligoparams}. Retained inputs include the 3995-m arm length, 55-m signal-recycling cavity, 257.2-kW circulating arm power, 1064-nm wavelength, 40-kg test masses, and input- and signal-recycling-mirror power transmissions 0.0148 and 0.325. The arm mirror-loss parameter is 37.5 ppm and the end-mirror power transmission is 5 ppm.

The signal-recycling tune phase is set to zero; the source-file value is 0.00244346 rad. The standard two-quadrature GWINC signal-recycled model supplies $M$, $\boldsymbol{H}$ and the internal-loss covariance $C$. This calculation does not propagate every higher-order spatial-mode field in the original commissioning model. A default aLIGO budget merged with the historical parameters supplies the classical spectrum. The same strain-referred floor is added to every configuration and excludes disturbances introduced by the added optics.

The existing source filter remains fixed at length 300 m, detuning $-25.6$ Hz, input transmission 797 ppm, end transmission 1 ppm and round-trip loss 100.275 ppm. Source injection loss is 0.071. The implemented squeezing-angle prescription uses rms angle 0.027 rad and mixes the two orthogonal source covariances with weights $\cos^2(0.027)$ and $\sin^2(0.027)$. It is the model's small-angle covariance prescription, not a measured time series of phase fluctuations. The source-squeezing cap is 17.4 dB. The reference has no added recycling network and is optimized for the inspiral integral, giving homodyne angle 1.553588 rad, source angle 0.007005 rad and 12.406588 dB generated squeezing. The reference and each new detector use efficiency 0.92, applied once at the final detection stage.

\subsection{Resonators, Source Matching And Loss Fields}
Vacuum quadratures have unit single-sided spectral density. In the pole approximation a resonator with angular coupling rate $\gamma$ and internal loss rate $\lambda$ has coherent reflection $A=(s-\gamma+\lambda)/(s+\gamma+\lambda)$ and vacuum coupling $L=-2\sqrt{\gamma\lambda}/(s+\gamma+\lambda)$. On the imaginary axis, $|A|^2+|L|^2=1$. The two-path filter gives $R=(A_1A_2+A_3)/2$ and $T=(A_1A_2-A_3)/2$. Choosing $\gamma_3=\gamma_1\gamma_2/(\gamma_1+\gamma_2)$ removes the linear term of the reflection numerator, leaving a cubic zero. The section on exact single-source matching gives the positive-width input filter that satisfies the matching condition in the main text.

The three-cavity and free-width comparisons use exact finite-round-trip resonator responses. For cavity length $L_c$ and round-trip power loss $\epsilon_{\rm rt}$, the small-loss half-width is $\lambda/(2\pi)=c\epsilon_{\rm rt}/(8\pi L_c)$. We assign $\epsilon_{\rm rt}=19$ ppm, using a published single-cavity measurement as a benchmark~\cite{mcculler}, not as a guaranteed network loss. The total length is divided equally between the three or seven added resonators. Each of the two prepared-input paths and the coherent return has propagation loss 0.002. This is a loss per path, not per mirror.

Every cavity loss contributes an independent vacuum input. When one such input reaches both measured outputs, its two transfer coefficients are propagated together before forming their covariance. This preserves the cross-spectrum. The prepared squeezed input and unused vacuum are likewise propagated through the complete network. Summing all output transfer outer products gives $V_o$. The two homodyne projections and detector vacua give $N_y$; the unit-response weights are $N_y^{-1}\boldsymbol{d}/(\boldsymbol{d}^{\dagger}N_y^{-1}\boldsymbol{d})$. The optimal-readout expression in the main text follows by constrained variance minimization. The section on the complete loss-aware network lists the complete matrices and loss ports.

\subsection{Waveform And Information Calculation}
The test strain is
\begin{equation}
 h(t)=A\Theta(t)(1-e^{-t/t_r})e^{-t/\tau}\cos(2\pi f_0t+\varphi),\qquad t_r=0.5\,\mathrm{ms}.
 \label{eq:methods-waveform}
\end{equation}
Its transform and analytical derivatives are given in the section on waveform derivatives and information. At fixed strain amplitude the single-sided Fisher matrix is
\begin{equation}
 \Gamma_{ij}=4\operatorname{Re}\int_{20\,\mathrm{Hz}}^{10\,\mathrm{kHz}}
 \frac{\partial_i\widetilde h^*\partial_j\widetilde h}{S_h}\,\mathrm{d}f,
 \qquad J=\Gamma_{ss}-\Gamma_{sn}\Gamma_{nn}^{-1}\Gamma_{ns},
\end{equation}
where $s=(f_0,\tau)$ and $n$ denotes the two amplitude quadratures. The precision factor $\mathcal G$ compares the resulting local shape information. Fisher errors describe local inference within the specified waveform family~\cite{cutler}. They are not a detection threshold or an astrophysical population forecast. A common amplitude chosen for reference signal-to-noise ratio 20 is retained in the waveform-recovery comparisons.

The operating-margin optimization uses 500 logarithmic grid points from 20 to 1500 Hz, 2-Hz steps from 1500 to 5000 Hz, 20-Hz steps above that band, and the inspiral endpoint 1570 Hz. Integrals use the trapezoidal rule. Validation grids replace the kilohertz spacing by 0.5 and 0.25 Hz. The large design gives $\mathcal G=4.250773$ and 4.251014 on those grids, a fractional difference $5.7\times10^{-5}$; the compact values are 1.282815 and 1.282817. The outer grids remain fixed, so these differences check the resolved target band rather than all possible integration errors.

\subsection{Optimization And Component Assignment}
The cubic and first-order families use their analytical input matches. The free-width family varies three feedback widths, three input widths and one return width independently. All families allow $0.05\leq r\leq0.985$, homodyne angles between 0.05 and $\pi-0.05$ rad, source angle between $-\pi/2$ and $\pi/2$, and squeezing between 0 and 17.4 dB. Independently varied widths are bounded between 80 and 50,000 Hz. The original resource search uses multiple starts and the constraint $\mathcal V\geq0.9001$ after refinement. The sections on optimization and the expanded resource comparison provide the search objectives, starts and serial comparison.

The operating-margin search starts from the saved resource design, first reducing $r$ if this alone can meet the target. SLSQP then optimizes all free parameters for maximum $\mathcal G$ subject to $\mathcal V\geq0.93$, with at most 200 iterations and objective tolerance $10^{-8}$. Both reported searches converge. The large solution reaches the reflectivity and one linewidth bound; the reported optimum is local to the stated search.

The component assignment is as follows. Define $g=\gamma/(2\pi)$ in Hz. The compact optimizer varies $r$, $g_f$, $g_P$, $\zeta_1$, $\zeta_2$, $\alpha$ and $s_{\rm dB}$, with $g_i=g_f/\sqrt{1-r^2}$. Its optimized widths are $g_f=8252.3332$ Hz, $g_P=4867.0627$ Hz and the derived $g_i$. For the larger circuit the array order is
\begin{equation}
 (r,g_{f1},g_{f2},g_{f3},g_{i1},g_{i2},g_{i3},g_P,\zeta_1,\zeta_2,\alpha,s_{\rm dB}).
\end{equation}
The feedback widths are 262.25168, 262.07049 and 452.57260 Hz. The input widths are 1320.09596, 8918.87272 and 50000 Hz; the return width is 10655.42370 Hz. The parameter table uses this same assignment.

\subsection{Static Tolerance Distribution}
Each physical linewidth is multiplied by $\exp(\sigma_w Z_j-\sigma_w^2/2)$, where independent standard-normal coordinates $Z_j$ are obtained from a scrambled Sobol sequence. We evaluate $2^8$ points at each of $\sigma_w=0.005,0.01,0.02,0.05$ for both circuits and both nominal design constraints, giving 4096 realized spectra. Sequence seeds are 20261125 for the compact circuit and 20261126 for the larger circuit. Original and reoptimized designs share the draws for a paired comparison. The factor order is feedback cavities, return cavity, then input cavities; it differs from the optimizer-array order and is documented separately.

Resonance centres, losses, lengths, homodyne angles and source settings remain fixed. The derived compact input width is perturbed independently, so a realization need not retain exact matching. Digital weights are recalculated for each realized static network. Quantiles describe this assigned distribution only. No statistical hypothesis test or reliability probability is inferred from the Sobol pass counts. The section on operating margin and recovery checks gives the full vectors and results.

\subsection{Gaussian-Noise Recovery And Coverage}
The recovery calculation uses 400 independent realizations within each configuration. Common standardized noise draws permit paired comparisons between configurations. The fixed strain amplitude has reference signal-to-noise ratio 20. For frequency spacing $\Delta f$, complex noise is generated as $\sqrt{S_h/(4\Delta f)}(X+iY)$ with independent standard-normal $X,Y$. A data-selected template bank initializes a bounded fit to frequency and logarithmic decay time. The two real amplitude coefficients are profiled analytically.

An unsuccessful L-BFGS-B termination triggers SLSQP from the returned point; the fallback is accepted only when it converges without worsening the objective by more than $10^{-8}$. All 1200 final fits converge. Frequency biases of 0.0143, 0.0084 and 0.0017 Hz are smaller than the corresponding sampling errors of the means. Coverage uses the fitted two-parameter Fisher matrix and the 95th percentile of $\chi^2_2$; its observed values are retained as 93.25\%, 92.75\% and 93.25\%. All trials are retained. The earlier 2400-trial campaign at the original operating points is retained separately in the section on likelihood recovery.

\subsection{Consistency Checks And Scope Of Stability}
A passive surrogate plant with vacuum inputs gives identity output covariance to the documented numerical tolerance, testing the independent loss fields and shared-port correlations. Lossless source matching, zero-recycling recovery and separate scalar/matrix implementations are also checked. The re-evaluation of the saved margin points and the 1200 waveform recoveries reproduce the reported values. The sections on numerical verification and operating margin record the checks and their grids.

For the tuned optical amplitude channel $m(s)$ and a stable passive return $F(s)$, $|mF|\leq1$ in the right half-plane gives $|1-rmF|\geq1-r>0$. This excludes unstable optical-return poles under those assumptions. It does not establish stability of detuned optomechanical dynamics, carrier-dependent springs or multivariable observatory controllers. The sections on carrier-driven displacement and optical stability give the conditional carrier-displacement calculation and this limited stability argument. Dynamic phase noise, unmeasured carrier leakage and new spatial-mode disturbances require additional inputs.

\section{Scope And Conventions}
The following sections derive the passive filters and noise propagation, document the historical Livingston-parameter calculation, and describe tests for the proposed optical module.

A frequency-domain field is represented by two quadratures. Vacuum has identity spectral covariance, and all spectra used for gravitational-wave inference are single-sided. Optical transfer functions use the Fourier convention with resonant denominators $\gamma-i\Omega$ for $\Omega=2\pi f$. The waveform transforms below use $e^{-2\pi i f t}$; only scalar strain spectra and real derivative inner products connect the waveform and optical calculations, and these observables are unchanged by consistent conjugation of the waveform basis. Complex conjugate transpose is denoted by $\dagger$. Matrix products at a given frequency are evaluated in their written order; they cannot generally be commuted when cavities are detuned.

The public optical parameters are processed by the GWINC 0.6.2 optical-noise model. The original cubic-example numerical grid is the union of 400 logarithmically spaced frequencies from $20$ to $1500\,$Hz, a $5\,$Hz grid from $1500$ to $5000\,$Hz, a $50\,$Hz grid from $5050$ to $10000\,$Hz, and the inspiral endpoint $1570\,$Hz. Integrals use the trapezoidal rule. A second grid containing every midpoint checks quadrature convergence. The choice of a relatively dense kilohertz grid resolves the selected optical enhancement and the waveform linewidth.

\section{Passive Cavity And Lattice Construction}
\subsection{Loss Channels Of One Resonator}
A single-ended cavity with coupling half-width $\gamma$ and internal loss half-width $\lambda$ has the scalar input-output relation
\begin{equation}
 b=A(s)a+L(s)\ell,\qquad
 A(s)=\frac{s-\gamma+\lambda}{s+\gamma+\lambda},\qquad
 L(s)=\frac{-2\sqrt{\gamma\lambda}}{s+\gamma+\lambda}.
 \label{eq:cavity}
\end{equation}
On the imaginary axis, $|A|^2+|L|^2=1$. Thus absorption and scattering introduce a distinct vacuum field even when their only visible effect on the coherent amplitude is attenuation. There is no assignment of a lower noise temperature to these optical vacuum channels.

For detuning $\Delta$ in hertz, define upper and conjugated-lower sideband coefficients $a_+=A[-2\pi i(f+\Delta)]$ and $a_-^*=A[-2\pi i(-f+\Delta)]^*$. The corresponding two-quadrature matrix is
\begin{equation}
 \mathsf A=\frac12
 \begin{pmatrix}
 a_++a_-^*&i(a_+-a_-^*)\\
 -i(a_+-a_-^*)&a_++a_-^*
 \end{pmatrix}.
 \label{eq:quad}
\end{equation}
The same construction is used for $\mathsf L$. At zero detuning these are scalar transfer functions times the identity. Carrier-phase offsets are represented by real rotations
\begin{equation}
 U(\theta)=\begin{pmatrix}\cos\theta&-\sin\theta\\
 \sin\theta&\cos\theta\end{pmatrix}.
\end{equation}
A propagation delay is a scalar factor $e^{2\pi if\tau_d}$; it is distinct from a carrier-phase rotation.

\subsection{Three-Cavity Lattice And Common Loss}
Let the first branch contain cavities 1 and 2 and the second branch contain cavity 3. The coherent transfer blocks are
\begin{equation}
 \mathsf R=(\mathsf A_2\mathsf A_1+\mathsf A_3)/2,
 \qquad \mathsf T=(\mathsf A_2\mathsf A_1-\mathsf A_3)/2.
\end{equation}
The loss coefficients to the two output ports are the paired matrices
\begin{equation}
 (\mathsf L_{x1},\mathsf L_{z1})=
 (\mathsf A_2\mathsf L_1,\mathsf A_2\mathsf L_1)/\sqrt2,
\end{equation}
\begin{equation}
 (\mathsf L_{x2},\mathsf L_{z2})=(\mathsf L_2,\mathsf L_2)/\sqrt2,
 \quad
 (\mathsf L_{x3},\mathsf L_{z3})=(\mathsf L_3,-\mathsf L_3)/\sqrt2.
 \label{eq:pairs}
\end{equation}
The opposite sign for cavity 3 is fixed by the output beamsplitter. These coefficients, together with the coherent transfer matrix, preserve the output vacuum covariance. Each cavity has an independent internal loss field, but one cavity's loss field remains correlated between both outputs.

\begin{figure}[tb]
    \centering
    \includegraphics[width=.98\textwidth,height=.75\textheight,keepaspectratio]{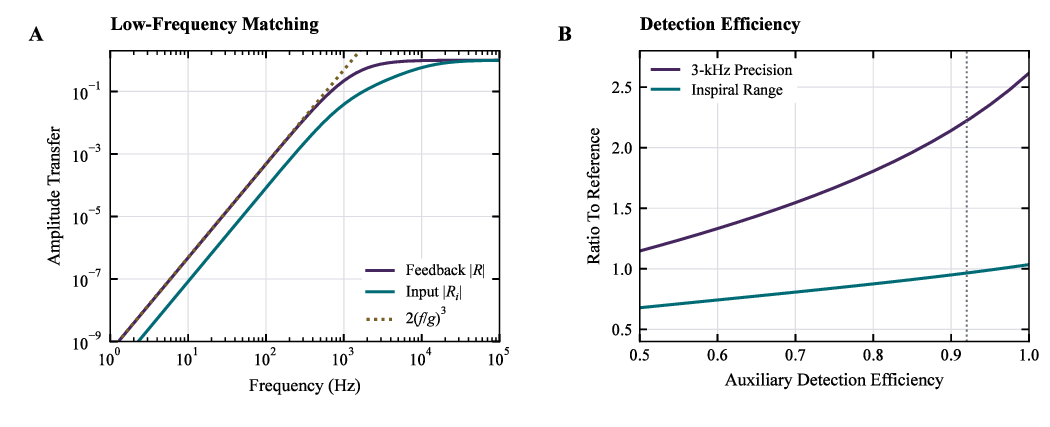}
    \caption{\textbf{Transfer And Detection Checks.} (A) Reflection amplitudes of the feedback lattice and its matched input lattice; the dotted line shows the cubic low-frequency asymptote. (B) Sensitivity to auxiliary detection efficiency with all other parameters frozen. The main detector remains at $92\%$ efficiency. Losing the second record is not equivalent to retaining the nominal two-port gain.}
    \label{fig:matching}
\end{figure}

In the resonant scalar case, write $S=\gamma_1+\gamma_2$, $P_0=\gamma_1\gamma_2$ and $u=\gamma_3$. Before imposing a constraint,
\begin{align}
 R(s)&=\frac{s^3+(P_0-Su)s}{(s+\gamma_1)(s+\gamma_2)(s+u)},\\
 T(s)&=\frac{P_0u-(S-u)s^2}{(s+\gamma_1)(s+\gamma_2)(s+u)}.
\end{align}
Taking $u=P_0/S$ removes the linear numerator term. The quadratic term is absent by the branch symmetry. For $\gamma_1=\gamma_2=\gamma$, this gives $R\simeq2(s/\gamma)^3$ at low frequency. Figure~\ref{fig:matching} displays the resulting amplitude slope.

When the internal loss half-width is identical in all three cavities, every all-pass coefficient is evaluated at $s+\lambda$. The reflection at the carrier is therefore
\begin{equation}
 R(0)=\frac{\lambda^3}{(\lambda+\gamma_1)(\lambda+\gamma_2)(\lambda+\gamma_3)}.
\end{equation}
For the nominal design this is of order $10^{-8}$ in amplitude. However, the field transmitted through the lattice encounters lossy storage, and the injected-state covariance changes at first order in $\lambda/\gamma_j$. A dark reflection port alone does not establish a small quantum-noise penalty.

The cubic zero follows from this topology and choice of widths. Combining all-pass responses interferometrically is an established filter-synthesis method; three cavities need not be the minimum for other topologies. The calculation below determines the corresponding source match and its effect on waveform information.

\section{Exact Single-Source Matching}
For a lossless reciprocal lattice, $|R|^2+|T|^2=1$ and $RT^*+TR^*=0$. The input matrix
\begin{equation}
 S_i=\begin{pmatrix}-R_i&T_i\\T_i&-R_i\end{pmatrix}
\end{equation}
is consequently unitary. Multiplying one row or column by a constant minus sign is an optical phase convention; it does not add squeezing or gain.

Substitute $v=-R_i a+T_i k$ and $w=T_i a-R_i k$ into the drive $tPRv+PTw$. One obtains
\begin{equation}
 x_{\rm drive}=P(-tRR_i+TT_i)a+P(tRT_i-TR_i)k.
 \label{eq:drive}
\end{equation}
The second term vanishes if $R_i/T_i=tR/T$. For the cubic lattice, set
\begin{equation}
 R_i=\frac{s^3}{D_i},\qquad T_i=\frac{N(s)}{tD_i},\qquad N(s)=\frac{\gamma^3-3\gamma s^2}{2}.
\end{equation}
Here $D_i=(s+\gamma'_1)(s+\gamma'_2)(s+\gamma'_3)$. The coefficients $K=\gamma^3/(2t)$ and $L=3\gamma/(2t)$ fix the desired input numerator $N_i=K-Ls^2$. A three-cavity lattice has $N_i=P'_0u-(S'-u)s^2$. The requirements are therefore $S'=L+u$, $P'_0=uS'$ and $u^2(L+u)=K$. The positive root $u$ of $u^3+Lu^2-K=0$ obeys $u\leq L/3$, since $K/L^3=4t^2/27\leq4/27$. The input widths are therefore real and positive:
\begin{equation}
 \gamma'_3=u,\qquad \gamma'_{1,2}=\frac{L+u\pm\sqrt{(L+u)(L-3u)}}{2}.
\end{equation}
The first two widths have sum $L+u$ and product $u(L+u)$, which proves the required matching numerator.

This construction also makes the source-resource accounting transparent. The coefficient vector $(tR,T)$ has squared norm
\begin{equation}
 |tR|^2+|T|^2=1-r^2|R|^2.
\end{equation}
A unitary input transformation rotates this row onto one input mode when the matching condition holds. Thus the squeezed-source drive coefficient has precisely this norm; it is not an extra independently amplified source. The second input is vacuum. The recycling interaction, not duplication of squeezed resources, generates the modified interferometer response.

The return cavity $P$ cancels out of the matching equation because it multiplies both terms in Eq.~\eqref{eq:drive}. It can therefore tune the kilohertz return phase while preserving the zero and the ideal single-source match. Nonidentical detunings and internal losses need not preserve that factorization. Their full two-quadrature matrices are retained numerically rather than canceled algebraically.

\section{Complete Loss-Aware Network}
\subsection{Return And Propagation Losses}
Denote the common propagation power loss by $\epsilon$ and put $a_p=\sqrt{1-\epsilon}$. The blocks seen by the closed loop are
\begin{equation}
 F=a_pPR,\quad T_x=a_pPT,\quad T_z=T,\quad R_z=R.
\end{equation}
For the three feedback-lattice loss vacua in Eq.~\eqref{eq:pairs}, the paired coefficients become $(a_pPL_{xj},L_{zj})$. The return-cavity loss field has pair $(a_pL_P,0)$. The return-propagation loss has pair $(\sqrt\epsilon\,\id,0)$. Closing the loop gives
\begin{gather}
 W=(\id-rMF)^{-1},\qquad E=\begin{pmatrix}t\id\\rT_z\end{pmatrix},\qquad
 B_v=WMFt,\quad B_w=WMT_x,\\
 P_v=\begin{pmatrix}tB_v-r\id\\T_z(rB_v+t\id)\end{pmatrix},\qquad
 P_w=\begin{pmatrix}tB_w\\rT_zB_w+R_z\end{pmatrix}.
\end{gather}
The stacked outputs are $P_v\bm v+P_w\bm w+EW\bm Hh+EW\bm n$ plus the loss contributions. A physical loss field with return and transmitted coefficients $L_{xj},L_{zj}$ contributes
\begin{equation}
 P_j=\begin{pmatrix}tWM L_{xj}\\rT_zWM L_{xj}+L_{zj}\end{pmatrix}.
\end{equation} These five independent fields are propagated through the same equation, so their correlations between measured ports are automatic.

The input lattice has three loss pairs $(L_{vj},L_{wj})$ of its own. Its phase convention transforms these to $(-L_{vj},L_{wj})$. After the two prepared-input propagation stages,
\begin{align}
 B_a&=a_p(-P_vR_i+P_wT_i),\\
 B_k&=a_p(P_vT_i-P_wR_i),\\
 B_{ij}&=a_p(-P_vL_{vj}+P_wL_{wj}).
\end{align}
The two independent propagation-loss vacua contribute $\epsilon(P_vP_v^\dagger+P_wP_w^\dagger)$. The complete output covariance is therefore
\begin{align}
 V_o={}&B_aV_aB_a^\dagger+B_kB_k^\dagger+EWCW^\dagger E^\dagger\\
 &+\sum_{j\in\mathrm{return}}P_jP_j^\dagger
 +\sum_{j=1}^3B_{ij}B_{ij}^\dagger
 +\epsilon(P_vP_v^\dagger+P_wP_w^\dagger).
 \label{eq:fullcov}
\end{align}
No loss field is omitted because it exits an unmeasured port. Both detectors subsequently add their own independent efficiency vacuum.

\subsection{Optimal Readout And Its Limits}
\begin{figure}[tb]
    \centering
    \includegraphics[width=.98\textwidth,height=.75\textheight,keepaspectratio]{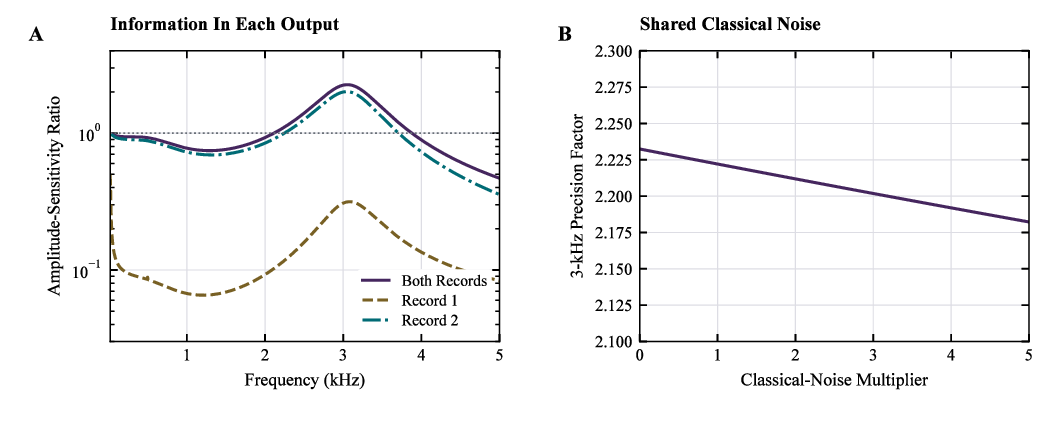}
    \caption{\textbf{Readout Comparisons.} (A) Optimal joint processing compared with using either homodyne record alone, at the same physical operating point. (B) Precision gain when the common generic strain-referred classical floor is scaled in both proposal and reference. This check does not include new optical-port technical noise.}
    \label{fig:ports}
\end{figure}

Let $\bm y_m$ be the two homodyne records after rescaling each detector by its efficiency. A linear estimator $\widehat h=\bm w^\dagger\bm y_m$ has unit response when $\bm w^\dagger\bm d=1$. Minimizing $\bm w^\dagger N_y\bm w$ under this constraint yields
\begin{equation}
 \bm w=\frac{N_y^{-1}\bm d}{\bm d^\dagger N_y^{-1}\bm d},\qquad
 S_h^{\rm q}=\frac1{\bm d^\dagger N_y^{-1}\bm d}.
\end{equation}
Keeping only record $j$ gives $S_{h,j}^{\rm q}=(N_y)_{jj}/|d_j|^2$. Figure~\ref{fig:ports} compares these cases. The full covariance includes cross-spectra; adding the two individual signal-to-noise ratios as though their noises were independent would generally be incorrect.

These weights apply to offline stationary likelihood analysis. Real-time readout would require a causal approximation, followed by a separate feedback design if the stream were used for control. Static-offset tests recalibrate the transfer functions and combination weights at each displaced operating point.

\section{Plant Parameter Audit}
The historical optical inputs are taken from LIGO-T2300439-v1.
The standard GWINC model supplies additional default parameters where required. The arm-loss combination in the quantum plant is
\begin{equation}
 \lambda_{\rm arm}=1-(1-\epsilon_m)^2(1-T_{\rm ETM}),
\end{equation}
with $\epsilon_m=37.5\,$ppm and $T_{\rm ETM}=5\,$ppm. The main signal-extraction loss includes beamsplitter loss and the standard coupling/TCS contribution. Exact propagation phases in the long arms and the main signal-extraction cavity are retained by the GWINC transfer function.

There are deliberate deviations from the source file. The signal-recycling tune phase is set to zero instead of $0.00244346\,$rad. The readout angle and source squeeze parameters are optimized rather than fixed at their commissioning-fit values. The squeezed-state covariance uses angular rms $0.027\,$rad. The bare photodetector efficiency is removed while constructing the incoming covariance, then applied separately at each final detector to avoid double counting. The existing source-filter geometry and detuning are fixed, including $L=300\,$m, $T_i=797\,$ppm, $T_e=1\,$ppm, round-trip loss $100.275\,$ppm, and detuning $-25.6\,$Hz.

The quantum plant uses the GWINC signal-recycled input--output model to obtain $M$, $H$ and the arm/extraction loss matrices. The model does not include complete spatial propagation through higher-order optical modes, even where the source parameter file specifies corresponding mode-mismatch values. The source-filter propagation is performed by the standard GWINC squeezed-noise routine. Its resulting covariance, including the implemented losses and source-angle mixture, is retained numerically.

For efficient optimization, the incoming covariance is written as
\begin{equation}
 V_a=V_0+[\cosh(2q)-1]A+
 \sinh(2q)[\cos(2\alpha)B+\sin(2\alpha)D],
 \quad q=\frac{\ln10}{20}s_{\rm dB}.
\end{equation}
The matrices $V_0,A,B,D$ are obtained by evaluating the source propagation at vacuum and at three squeeze angles. This is a covariance decomposition, not an additional approximation to the source's frequency dependence. A two-angle mixture with weights $\cos^2\sigma$ and $\sin^2\sigma$ implements the source angular-rms prescription used in the model.

The classical floor is constructed by merging the historical file into GWINC's default aLIGO budget and subtracting that budget's quantum contribution. It is clipped at zero to avoid negative roundoff. This floor is shared, strain-referred and generic. It excludes new-cavity coating motion, new scatter paths, local-oscillator noise, electronics noise and carrier-to-phase conversion in the added network. The floor-multiplier test in Fig.~\ref{fig:ports} scales this same floor in both reference and proposal; it does not test arbitrary new noise injected at optical ports.

\section{Waveform Derivatives And Information}
Write $a=1/\tau$, $b=a+1/t_r$, and $z_\mp(q)=q+2\pi i(f\mp f_0)$ for a real decay rate $q$. At nominal phase zero, the cosine and sine transform templates are
\begin{align}
 C(f)&=\frac12\left[\frac1{z_-(a)}+\frac1{z_+(a)}
 -\frac1{z_-(b)}-\frac1{z_+(b)}\right],\\
 S(f)&=\frac1{2i}\left[\frac1{z_-(a)}-\frac1{z_+(a)}
 -\frac1{z_-(b)}+\frac1{z_+(b)}\right].
\end{align}
For a convenient local shape basis define
\begin{align}
 U(f)&=\frac1{2\tau}\left[\frac1{z_-^2(a)}+\frac1{z_+^2(a)}
 -\frac1{z_-^2(b)}-\frac1{z_+^2(b)}\right],\\
 V(f)&=\frac1{2i\tau}\left[\frac1{z_-^2(a)}-\frac1{z_+^2(a)}
 -\frac1{z_-^2(b)}+\frac1{z_+^2(b)}\right].
\end{align}
In the time domain, $U$ and $V$ correspond to $(t/\tau)$ times the cosine and sine waveform envelopes. The physical derivatives are $\partial_{\ln\tau}h=A U$ and $\partial_{f_0}h=-2\pi\tau A V$. Signs of nuisance templates do not change the marginalized information, but the sign of the frequency conversion is retained when plotting the covariance ellipse.

Define $p=(C,S,U,V)$ and compute
\begin{equation}
 G_{ij}=4\operatorname{Re}\int p_i^*p_j/S_h\,\dd f.
\end{equation}
The reference amplitude is set by $A=20/\sqrt{G_{00}^{(0)}}$, separately for each test waveform, and is then held fixed between optical configurations. Partition $G$ into nuisance coordinates $n=(C,S)$ and shape coordinates $s=(U,V)$, and define $J_{UV}=G_{ss}-G_{sn}G_{nn}^{-1}G_{ns}$. The covariance in the $(U,V)$ coordinates is $(A^2J_{UV})^{-1}$. This amplitude-normalized shape matrix is related by a nonsingular change of coordinates and the common amplitude factor to the physical-parameter Fisher matrix in the main text. Generalized eigenvalues relative to the corresponding reference are invariant under these transformations. We write $\mathcal B=\lambda_{\min}(J_{UV},J_{UV,0})=\mathcal G^2$ for the information ratio used by the optimization. Physical standard deviations follow as
\begin{equation}
 \sigma_{\tau}=\tau\sqrt{(A^2J_{UV})^{-1}_{11}},\qquad
 \sigma_{f_0}=\frac{\sqrt{(A^2J_{UV})^{-1}_{22}}}{2\pi\tau}.
\end{equation}
The plotted joint contours use the two-dimensional Gaussian $68\%$ threshold $\chi^2=2.29575$. They should not be interpreted as full posterior credible regions for a low-SNR or waveform-mismatched signal.

\begin{table}[t]\caption{Worst-direction precision gain at fixed waveform amplitude. Columns give decay time. The network is not retuned across these waveforms.}
\begin{ruledtabular}\begin{tabular}{rrrr}
$f_0$ (Hz) & $5\,$ms & $10\,$ms & $20\,$ms\\
2000 & 0.931 & 0.929 & 0.928 \\
2500 & 1.403 & 1.402 & 1.402 \\
2750 & 1.829 & 1.837 & 1.841 \\
3000 & 2.194 & 2.222 & 2.234 \\
3250 & 2.020 & 2.033 & 2.037 \\
3500 & 1.543 & 1.535 & 1.531 \\
4000 & 0.909 & 0.900 & 0.896 \\

\end{tabular}\end{ruledtabular}
\end{table}

\section{Optimization And Comparison}
The source squeeze factor is bounded between zero and $17.4\,$dB. The proposal search uses SLSQP, three initial optical configurations, and logarithmic cavity-width coordinates. Its numerical bounds are $0.1\leq r\leq0.985$, $400\leq\gamma/(2\pi)\leq7000\,$Hz, $100\leq\gamma_4/(2\pi)\leq30000\,$Hz, $1.3\leq\zeta\leq1.8$ and $-0.2\leq\alpha\leq0.2$ rad. The objective maximizes $\log\mathcal B$ subject to a specified inspiral-volume constraint. The nominal result lies on the upper bound in $r$ and on the $\mathcal V=0.9$ boundary. The optimization is local to these bounds and initial configurations.

The search also tests $\mathcal V\geq0.95$ and $0.97$, and a common cavity loss of $15\,$Hz. At $3\,$Hz the best returned values were $\mathcal B=1.24470$ for the $0.95$ constraint and $0.98201$ for the $0.97$ constraint. At $15\,$Hz the feasible $0.9$ search returned $\mathcal B=0.92918$; the stricter two searches did not find feasible points in the stated domain. Failed searches are retained separately. Their termination does not rule out feasible points from other starts or in other circuit families.

The fixed-recycling comparison uses 30 signed reflectivities and five scalarized objectives. Each optimizes homodyne and source parameters with multiple initial values. Its optical return has no added loss. The ideal-readout comparison uses the same sampled reflectivities and optimizes source angle and strength while granting a frequency-dependent readout. For a real homodyne vector $q$ at each frequency,
\begin{equation}
 S_{h,\rm opt}^{\rm q}=\frac1{\lambda_{\max}(Q_h,N)},\quad
 Q_h=\eta\operatorname{Re}(HH^\dagger),\quad
 N=\eta\operatorname{Re}V+(1-\eta)\id.
\end{equation}
This computation is a generalized Rayleigh-quotient optimization. It imposes no optical realizability or loss cost on the varying readout angle.

To avoid underestimating a scheduled mixture by averaging minimum eigenvalues, the envelope uses the maximum generalized eigenvalue of each sampled shape matrix. If $J_j\preceq b_jJ_0$, then any convex combination obeys the same inequality with $b=\sum p_jb_j$. Linear programming maximizes $b$ under the inspiral-volume constraint. At $\mathcal V=0.9$ the result is $2.48026$ for the relaxed family. It is an upper bound for the matrix average within the supplied finite set. It is not a continuous-search upper bound, a quantum Cram\'er--Rao bound, or a general resource-matched optimum over seven-cavity circuits.

The fixed baseline parameters allow the matrix ratios and envelopes to be recalculated independently of the optimization.

\section{Physical Scales And Disturbance Requirements}
The exact resonator check uses round-trip time $\tau_c=2L_c/c$, input amplitude reflectivity $\rho=\exp(-\gamma\tau_c)$, and round-trip internal attenuation $a=\exp(-\lambda\tau_c)$. The exact coefficients are
\begin{align}
 A_{\rm ex}(\Omega)&=\frac{\rho-ae^{i\Omega\tau_c}}{1-\rho a e^{i\Omega\tau_c}},\\
 L_{\rm ex}(\Omega)&=-\frac{\sqrt{(1-\rho^2)(1-a^2)}e^{i\Omega\tau_c/2}}
 {1-\rho a e^{i\Omega\tau_c}}.
\end{align}
They obey $|A_{\rm ex}|^2+|L_{\rm ex}|^2=1$ and reduce to Eq.~\eqref{eq:cavity} in the short-round-trip limit. The convention for the loss-field phase does not affect its vacuum covariance. For $L_c=75.55\,$m, the free spectral range is $1.984\,$MHz, much larger than the analysis band. The leading small-round-trip-loss expression $\lambda/(2\pi)=c\epsilon_{\rm rt}/(8\pi L_c)$ differs negligibly from the exact attenuation relation at $19\,$ppm.

\begin{table}[t]\caption{Auxiliary resonator values for the nominal design. Each length is $75.55\,$m in this example. $T_{\rm in}=1-\exp(-2\gamma\tau_c)$ is the exact chosen input power transmission.}
\begin{ruledtabular}\begin{tabular}{lrr}
Resonator & Half-width, Hz & $T_{\rm in}$\\
Feedback 1 & $1601.92$ & $0.010094$\\
Feedback 2 & $1601.92$ & $0.010094$\\
Feedback 3 & $800.96$ & $0.005060$\\
Input 1 & $13863.40$ & $0.084057$\\
Input 2 & $958.44$ & $0.006052$\\
Input 3 & $896.46$ & $0.005662$\\
Return phase & $3375.15$ & $0.021149$\\
\end{tabular}\end{ruledtabular}
\end{table}

A static length offset changes a cavity's resonance by $|\delta f|=(c/\lambda_0)|\delta L|/L_c$, giving $3.73\,$Hz per picometre at the above length and wavelength. The offset study uses a fixed random seed, 48 independent realizations per nonzero setting, seven detuning draws, and three carrier-phase draws. It is a sensitivity study conditional on a maintained operating point. A stable optical cavity does not by itself establish stability of the interferometer's multivariable optomechanical controller. In particular, detuning can couple amplitude and phase quadratures and change radiation-pressure feedback.

In an exactly resonant, zero-phase network, the auxiliary blocks are scalar in quadrature space. The tuned interferometer transfer is triangular, so the diagonal optical return sets the optical resonance denominators. The nominal circuit therefore avoids an unstable negative-dispersion element. Detuning, controllers and acquisition trajectories require an augmented dynamical model extending below the $20\,$Hz inference band.

For engineering design, each new noise source must be specified by its physical injection point and calibrated transfer to both homodyne records. A measured $2\times1$ disturbance vector $d_j(f)$ enters the combined estimator through $G_j=\bm w^\dagger d_j$. The added strain spectrum is then $\sum_j|G_j|^2S_j$ for independent disturbances, with cross-spectra included when disturbances are correlated. The main manuscript's shared classical floor cannot determine these couplings. Carrier leakage, contrast defect, resonator mirror displacement, path motion, local-oscillator intensity/phase noise and electronic noise therefore remain explicit open items.

At constant round-trip loss, simultaneous scaling $f\mapsto kf$, $\gamma_j\mapsto k\gamma_j$ and $L_j\mapsto L_j/k$ preserves the dimensionless passive circuit. A $100\,$kHz optical analogue would use approximately $2.27\,$m cavities for the same normalized $19\,$ppm-loss example. Verifying matching and two-output covariance in such a prototype would test the synthesis and optical noise model. An analogue cannot validate the real test-mass susceptibility, site seismic noise, or the detector control system.

\subsection{Four-Stage Experimental Protocol}
First characterize each resonator independently: linewidth, detuning, round-trip loss, mode overlap and calibrated phase response. Assemble each lattice and measure its two-port transfer matrix using coherent sidebands. A fit to the complete complex response is required; observing a dip in reflected power alone does not verify the cubic zero or its phase.

Second inject a controlled field through the nominal unused-vacuum input while measuring its transfer into the interferometer drive. With all transfer calibrations fixed, compare the measured residual with $tRT_i-TR_i$. A classical probe measures this coefficient without changing the vacuum-noise model. Then remove the probe, inject the single squeezed source, and verify the output covariance and detection-efficiency calibration.

Third close the coherent return around the optical plant analogue and inject a known signal waveform. Measure $N_y(f)$ and $\bm d(f)$ from independent records. Form the joint estimator with calibration data distinct from the validation injections, and compare its uncertainty with each output channel alone and with the bypass reference. The power, source squeezing and waveform amplitude are held fixed. Independent calibration separates the transfer-function test from the gain measurement.

Finally measure dynamic disturbances with the carrier present: seven cavity-length spectra, relative path-phase spectra, local-oscillator noise and backscatter. Convert those spectra to estimator noise using measured transfer functions and their cross correlations. Independent scalar noise allowances cannot replace a joint covariance when disturbances are correlated. A full closed-loop model and out-of-sample waveform recovery then test whether the optical gain survives control.

\subsection{A Conditional Technical-Noise Allowance}
If an additional independent disturbance contributes $S_{\rm add}(f)\leq \delta S_h(f)$ at every frequency in the inference integral, the corresponding Fisher matrix obeys
\begin{equation}
 \Gamma_{\rm new}\succeq\frac{\Gamma_{\rm nominal}}{1+\delta}.
\end{equation}
The same inequality holds after nuisance minimization, so the worst-direction precision gain is at least $\mathcal G/\sqrt{1+\delta}$. For $\delta=0.1$, the original cubic design gives $2.119$ for the specified waveform. This is a budget inequality, not a measured noise allowance: it assumes a pointwise bound over the full inference band and includes no correlated disturbance or calibration bias. The inspiral trade-off also changes if such noise lies in its band, so this estimate cannot be added to the equal-volume comparison while keeping that comparison's constraint fixed.

\section{Numerical Verification}
The numerical consistency checks test six passive-vacuum cases with cavity losses $0$, $3$ and $15\,$Hz and two detuning patterns. Phase offsets and $0.2\%$ propagation loss are included. The largest identity-covariance residual is below $2.0\times10^{-14}$. The ideal matching residual is $3.57\times10^{-16}$; the lossless zero-recycling PSD differs from the reference by $3.0\times10^{-15}$ at most. A separate scalar resonant implementation agrees with the matrix implementation at $3.0\times10^{-15}$ relative precision. These checks test loss-field propagation and the consistency of the optical implementations.

The doubled frequency grid changes the inspiral-volume ratio by $-2.35\times10^{-6}$ fractionally and the shape-information ratio by $-8.03\times10^{-6}$. Exact finite-round-trip resonators change the nominal information from $4.93775$ to $4.93782$. The addition of $100\,$m propagation in the return path gives $4.93991$. The loss, insertion, detector-efficiency and shared-classical-floor sweeps are evaluated directly from the same network model.

The code and data supporting this study will be provided by the corresponding author upon reasonable request.

\section{Scope And Unresolved Detector Tests}
The calculation establishes source matching and a targeted local precision gain in the specified model. The $19\,$ppm loss benchmark comes from a single resonator; the combined $529\,$m seven-resonator circuit and $0.2\%$ propagation losses remain design targets. Their joint performance must be measured.

A detector forecast requires a current noise budget, spatial-mode and carrier propagation, measured optical losses and homodyne performance, and full closed-loop dynamics. The comparator search should also extend to other resource-matched coupled-cavity designs. Realistic waveform populations and detector-network analysis are needed to translate local precision into an astrophysical benefit.

Comparison with earlier designs should use transfer matrices, accessible ports and optical resources. Relevant approaches include frequency-dependent filtering, twin signal recycling, intracavity filtering, amplitude-filter auxiliary readout and coherent feedback~\cite{kimble,twin,wang,corbitt,khalili,bottner}. The static envelope reported here covers the tested settings only; it does not cover all these architectures or the multiparameter receivers of Ref.~\cite{ding}.

\section{Expanded Resource Comparison}
The results in this section are additional to the original cubic-circuit tests above. The first-order family uses one cavity in one arm of each balanced two-path lattice, with an empty second arm. Its transfers are
\begin{equation}
 (R,T)=\left(\frac{s}{s+\gamma},\frac{-\gamma}{s+\gamma}\right),\quad
 (R_i,T_i)=\left(\frac{s}{s+\gamma/t},\frac{-\gamma/t}{s+\gamma/t}\right).
\end{equation}
Substitution gives
\begin{equation}
 tRT_i-TR_i=
 \frac{-s\gamma+s\gamma}{(s+\gamma)(s+\gamma/t)}=0.
\end{equation}
The unused-input drive cancels, but the independent cavity-loss channels do not. In the common-loss pole model, replacing $s$ by $s+\lambda$ preserves this coherent identity. The numerical search and validation retain actual loss ports and use exact finite-round-trip transfer functions for the reported refined designs.

For the free-width family the feedback widths $(g_1,g_2,g_3)$, input widths $(g'_1,g'_2,g'_3)$ and return width $g_4$ are independent positive ordinary frequencies in hertz. The cubic constraints are removed; the two-path network equations are unchanged. For the serial comparator, $T=0$, the return transfer is a product of seven all-pass reflections, and the auxiliary output is the untouched vacuum input. Its reflection transfer must be the identity, not a lossy return reflection. This distinction is necessary for vacuum preservation. Three serial cavities share $g_A$, four share $g_B$, so this is a restricted serial comparison.

The tested families share $r\in[0.05,0.985]$, $g\in[80,50000]\,$Hz for every independently searched width, homodyne angles in $[0.05,\pi-0.05]$, squeeze angle in $[-\pi/2,\pi/2]$ and source squeezing in $[0,17.4]\,$dB. Dependent matched-input widths follow the analytical formula and are not independently bounded. There are six initial starts for the free-width family and eight for each of the other families. SLSQP minimizes $-\log\mathcal B$ subject to $\mathcal V\geq0.9$. Every initial point and termination state is saved, including failed starts. The best feasible point is refined with exact resonators, $2\,$Hz integration spacing in the target band, and $\mathcal V\geq0.9001$. Validation uses $0.5\,$Hz spacing. This is not a global search certificate.

The reported cavity loss in ordinary-frequency units is
\begin{equation}
 \ell=\frac{c(19\times10^{-6})N}{8\pi L_\Sigma},
\end{equation}
where $N=3$ or $7$. Thus the same total length does not imply the same loss half-width when the cavity count changes. The source filter length is excluded because it is fixed in every case. Insertion loss is $0.002$ at each of the two prepared-input channels and the coherent-return channel, rather than independently at every mirror. The convention is deliberately explicit; an actual implementation must sum its measured propagation losses and may exceed this budget.

\begin{table*}[t]
\caption{Selected frozen finite-length designs. Widths are in Hz; angles are in radians. Rows give the numerical designs to the precision shown. The first-order width order is feedback, return; its input width is feedback$/\sqrt{1-r^2}$. The free-width order is feedback three, input three, return.}
\begin{ruledtabular}\begin{tabular}{p{.25\textwidth}p{.68\textwidth}}
Design & Parameters\\
First order, 48.0 m & $r=0.985000$; widths $4445.050, 4930.500$\\
 & $\zeta_1,\zeta_2,\alpha,s_{\rm dB}=(1.567730, 1.559816, 0.001112, 12.377175)$\\
First order, 112.0 m & $r=0.985000$; widths $2412.513, 6319.178$\\
 & $\zeta_1,\zeta_2,\alpha,s_{\rm dB}=(1.581443, 1.556196, 0.001687, 12.364042)$\\
First order, 528.8 m & $r=0.985000$; widths $1549.438, 8225.309$\\
 & $\zeta_1,\zeta_2,\alpha,s_{\rm dB}=(1.601582, 1.552112, 0.001674, 12.371344)$\\
Free widths, 112.0 m & $r=0.985000$; feedback $(904.058,1528.125,4866.639)$\\
 & input $(50000.000,50000.000,11078.733)$; return $1911.038$\\
 & $\zeta_1,\zeta_2,\alpha,s_{\rm dB}=(1.574033, 1.598395, -0.010199, 11.730540)$\\
Free widths, 528.8 m & $r=0.985000$; feedback $(243.325,243.325,408.286)$\\
 & input $(1003.996,13440.530,50000.000)$; return $11233.192$\\
 & $\zeta_1,\zeta_2,\alpha,s_{\rm dB}=(1.567841, 1.760744, -0.000747, 11.905402)$\\
\end{tabular}\end{ruledtabular}
\end{table*}

The generalized channel reproduces the original cubic calculation and explicitly retains each cavity's two correlated output contributions. At the selected operating points a passive surrogate plant and vacuum inputs give identity covariance with maximum residual below $2.7\times10^{-12}$. The residual is larger for the narrow free-width circuit than for the original example because its return denominator is smaller. The first-order matching residual is $1.54\times10^{-16}$. These tests check vacuum-noise conservation in the implementation.

For the compact first-order design, changing target-band integration spacing from $0.5$ to $0.125\,$Hz changes $\mathcal B$ by $2.6\times10^{-6}$ relatively. For the $528.8\,$m free-width design the change is $4.3\times10^{-5}$; the intermediate $0.25\,$Hz result differs by $1.14\times10^{-4}$. We therefore quote gains to three significant figures, without interpreting small grid changes as monotone convergence or machine-precision accuracy. The outer integration ranges retain their documented logarithmic/coarser grids.

\section{Band Objective And Independent Waveform Grid}
For fixed design vector $p$, define $\mathcal B_j(p)$ by nuisance-marginalized Fisher information for the $j$th training waveform. We solve
\begin{equation}
 \max_{p,b}\ b,\qquad
 \mathcal B_j(p)\geq b\quad(\forall j),\qquad
 \mathcal V(p)\geq0.9001.
\end{equation}
The five training frequencies span $2.5$--$3.5\,$kHz in $250\,$Hz steps, all with $10\,$ms decay. Four starts are retained per family for the initial pole-model search; exact finite-length refinement follows. A $25\,$Hz waveform-frequency grid with $5$, $10$ and $20\,$ms decays is then evaluated without refitting the design. Points coinciding with training frequencies remain in the reported minimum; intermediate frequencies and the other decay times supply the additional validation cases. The search total length is $528.824\,$m.

The minimum gains on the full $2.5$--$3.5\,$kHz validation set are $1.946$ (three-cavity match) and $2.099$ (seven free widths). A second evaluation adds four nuisance amplitudes: cosine and sine coefficients for modes centered at $f_0-350\,$Hz with $8\,$ms decay and $f_0+250\,$Hz with $6\,$ms decay. Their central frequencies and decay times are fixed while their amplitudes are marginalized. The target mode's frequency and decay remain the two parameters of interest. The minima become $1.943$ and $2.095$. This test does not marginalize unknown secondary frequencies or include frequency drift; it cannot substitute for calibrated multi-component post-merger waveforms ~\cite{soultanis}.

The $3\,$kHz optimized large circuit is narrower than the band-optimized design and is worse than the reference for some frequencies away from the target. Its central gain therefore cannot be assigned to an entire remnant population. The waveform tables cover $2$--$4\,$kHz and all tested decay times.

\section{Likelihood Recovery Calculation}
The original-design recovery distributions and signal-strength comparison are shown in main-text Fig.~5A,B; the separate margin-design recoveries appear in main-text Fig.~3. The following definitions supply their likelihood and normalization.
Write the Fourier-domain signal as $\widetilde h=a_c u_c+a_s u_s$, where
\begin{align}
 z_\mp(a)&=a+2\pi i(f\mp f_0),\\
 u_c&=\left[\tfrac12(z_-^{-1}+z_+^{-1})\right]_{a=1/\tau+1/t_r}^{a=1/\tau},\\
 u_s&=\left[(z_-^{-1}-z_+^{-1})/(2i)\right]_{a=1/\tau+1/t_r}^{a=1/\tau}.
\end{align}
The bracket means the upper evaluation minus the lower evaluation. Sampling is on positive frequencies $20$--$10000\,$Hz with $\Delta f=2\,$Hz. Independent complex noise is generated as
\begin{equation}
 \widetilde n_k=\sqrt{\frac{S_h(f_k)}{4\Delta f}}(X_k+iY_k),
 \quad X_k,Y_k\sim\mathcal N(0,1).
\end{equation}
Thus $\mathbb E|\widetilde n_k|^2=S_h/(2\Delta f)$, consistent with the one-sided inner product $(a|b)=4\Delta f\,\operatorname{Re}\sum a_k^*b_k/S_h$. Each configuration uses its own spectrum and the same strain amplitude chosen for reference SNR $10$ or $20$. Standardized random draws are paired across configurations, while distinct trials are independent.

At fixed $f_0,\tau$, define $G_{ij}=(u_i|u_j)$ and $b_i=(u_i|d)$. The maximum-likelihood amplitude is $\widehat a=G^{-1}b$ and the profile log likelihood, up to a data-only constant, is
\begin{equation}
 \log\mathcal L_{\rm prof}=\tfrac12 b^T G^{-1}b.
\end{equation}
A coarse bank spans $f_0=2800$--$3200\,$Hz in $10\,$Hz steps and $\tau=6,10,18\,$ms. Its largest data-dependent profile likelihood initializes L-BFGS-B in the same frequency window with $2\leq\tau\leq50\,$ms. Optimization variables are $(f_0-3000)/100$ and $\log(\tau/10\,\mathrm{ms})$. This declared window is prior search information, not a test of blind detection.

For each of six configuration/SNR ensembles we retain all 400 fits. Solver success counts are $394,395$ for the reference, $396,395$ for the compact first-order circuit and $396,397$ for the larger free-width circuit, in SNR order $10,20$. All fits are retained, including unsuccessful solver terminations. Reported standard-deviation intervals use the normal-sample chi-square approximation; they describe Monte Carlo sampling uncertainty, not a posterior for a particular event. The local joint Wald statistic uses the nuisance-marginalized model Fisher matrix at each recovered point and a two-degree-of-freedom $95\%$ threshold. Its low-SNR reference coverage is $92.75\%$, so the local Gaussian approximation is not perfectly calibrated there.

The likelihood derivatives and the analytic waveform basis are checked against centered finite differences at a displaced parameter point. Relative derivative errors are below $2.1\times10^{-9}$. The finite-SNR results are not an independent validation of the optical plant, since both injection noise and likelihood use the same model spectrum. Their purpose is to test whether the local Fisher prediction translates to nonlinear recovery in that model.

The waveform-mismatch experiment is separate and contains no noise. It injects a $3080\,$Hz, $6\,$ms component at phase $0.7$ rad with amplitudes $0$, $0.05$, $0.15$ and $0.30$ relative to the primary. A single-mode fit leaves frequency and decay biases even at infinite SNR. At amplitude $0.15$, the larger free-width circuit gives frequency bias $-0.573\,$Hz and decay bias $-0.641\,$ms. These exceed its nominal statistical uncertainties ($0.370\,$Hz and $0.232\,$ms at reference SNR $20$). Waveform bias must therefore be included when translating statistical precision into physical parameter accuracy.

\section{Carrier-Driven Displacement}
Main-text Fig.~5C reports the displacement scan. This section gives the carrier-to-sideband transfer used in that calculation.
Consider one resonant cavity in angular-frequency units:
\begin{equation}
 \dot a=-(\gamma+\lambda-i\delta\omega)a+
 \sqrt{2\gamma}\,b_{\rm in}+\sqrt{2\lambda}\,\ell,
 \qquad b_{\rm out}=b_{\rm in}-\sqrt{2\gamma}\,a.
\end{equation}
For a real incident carrier amplitude $\beta$, the steady carrier is $\bar a=\sqrt{2\gamma}\beta/(\gamma+\lambda)$. Linearizing displacement gives the internal drive $i\bar a\omega_0\delta L/L_c$. With $q_2=(a-a^\dagger)/(i\sqrt2)$, its effect equals the phase-quadrature loss-vacuum transfer times
\begin{equation}
 \chi_L=\frac{\bar a}{\sqrt\lambda}\frac{\omega_0}{L_c}
 =\frac{\sqrt2\beta\sqrt{\gamma/\lambda}}{\gamma+\lambda}
   \frac{\omega_0}{L_c}.
\end{equation}
This expression includes both the cavity susceptibility and the signal's quadrature normalization when multiplied by the retained loss-port map. The limiting case $\lambda\to0$ is finite in the product, although the separated factor diverges; calculations here use nonzero loss.

Let $B_j$ be the four-output-quadrature transfer from that cavity's loss vacuum, $Q$ the homodyne projection, and $w^\dagger$ the fixed unit-response digital combining row. Then
\begin{equation}
 K_j(f)=w^\dagger(f)Q B_j(f)e_2\chi_{L,j},\qquad
 S_h^{\rm add}=\bm K S_L\bm K^\dagger.
\end{equation}
For independent cavities $S_L$ is diagonal. The reported scan assigns the same flat displacement ASD to every cavity and $P_c=1\,$mW to each incident carrier. For main-text Fig.~5C, the retained precision is $\sqrt{\lambda_{\min}(J_{\rm noisy},J_{\rm nominal})}$, with the two shape-information matrices evaluated at identical optical settings and frozen readout weights. The quoted displacement thresholds are the 90\% crossings of these curves. This is a target-waveform budget, not a pointwise $10\%$ PSD inequality and not a recalculation of the inspiral-volume constraint under that added noise. Real non-flat noise and correlations must be propagated with the full matrix $S_L$.

The carrier phases and powers are assigned locally and are not a self-consistent carrier solution for the complete network. Detuned carriers, spatial-mode leakage, control sidebands and radiation pressure from the residual carrier are outside this calculation. The requirement can nevertheless be tested: measure $P_c$, the complex coupling $K_j$, and $S_L$ on a bench, then replace the assignments. A displacement derivative of the isolated reflected carrier agrees with the port formula to $6.3\times10^{-12}$ relative precision.

\section{Scope Of The Optical Stability Argument}
The resonant tuned model has a lower-triangular quadrature transfer. Its amplitude channel describes a passive optical reflection; a product or reciprocal network of stable passive cavities is contractive for $\operatorname{Re}s>0$. If $m(s)$ is that plant channel and $F(s)$ the return, then
\begin{equation}
 |r m(s)F(s)|\leq r<1,\qquad
 |1-rm(s)F(s)|\geq1-r.
\end{equation}
Therefore no zero of the return difference can lie in the open right half-plane under these assumptions. For a propagation delay $d\geq0$, $|e^{-sd}|\leq1$ there, so that delay does not invalidate the contraction. This is a standard passivity/small-gain argument applied to the optical subsystem; it is not a new general stability theorem. The full plant also contains mechanical response and external controllers. Detuning couples quadratures and can introduce carrier-dependent feedback. No claim about stability of those omitted dynamics follows from this scalar optical calculation.

\section{Information In Each Measured Port}
Main-text Fig.~4 shows the readout spectra, joint science trade-off and electronic phase scan for the original designs. The derivation and numerical conventions are given here.
For a positive Hermitian matrix $V$, subtract $(V_{21}/V_{11})y_1$ from $y_2$. The resulting second record has noise variance $V_{22}-|V_{12}|^2/V_{11}$ and zero covariance with the first. Its signal response is $h_2-(V_{21}/V_{11})h_1$. Adding their independent information contributions proves Eq.~(\ref{eq:SMinnovation}) below:
\begin{equation}\label{eq:SMinnovation}
 \bm h^\dagger V^{-1}\bm h=|h_1|^2/V_{11}
 +\frac{|h_2-V_{21}h_1/V_{11}|^2}{V_{22}-|V_{12}|^2/V_{11}}.
\end{equation}
The source and loss fields used to form $V$ are unchanged from the full finite-round-trip network. Readout efficiency is added before the innovation decomposition. The same strain-equivalent classical floor is then added to the scalar quantum sensitivity, following the common modeling convention throughout the manuscript. The identity is verified numerically to $9\times10^{-16}$ relative error on the saved design grids.

Dropping a readout means discarding its electrical data while leaving the optical network fixed. It does not mean removing a beamsplitter, changing a termination or redirecting the discarded optical field. The single-channel spectra are $V_{jj}/|h_j|^2+S_{\rm cl}$. The frequency-partitioned combiner uses unit-response weights for both branches and computes its noise as $w_FVw_F^\dagger$, retaining cross terms throughout the transition band. Since the inspiral integration ends at $1570$ Hz, its volume is unchanged by construction. The high-frequency gain is a numerical result, not a bound for all waveform frequencies.

The readout calculation evaluates both frozen optical designs on a $1$-Hz high-frequency grid and repeats the calculation at $0.5$ Hz. The relative changes of the optimized precision factors are $1.05\times10^{-5}$ and $1.38\times10^{-4}$, respectively; quoted gains are limited to appropriate precision. The constant-phase threshold changes from $1.26896$ to $1.26893$ rad in the compact circuit. Where no threshold crossing occurs within the declared search interval, no extrapolated tolerance is assigned.

Equation~\eqref{eq:SMinnovation} quantifies an accessible-record information gain; it makes no claim about the quantum Fisher information of the complete unmeasured optical state. The calibration test rotates the already detected electronic record. Optical local-oscillator angle noise instead changes the quadrature measurement itself and must be propagated at the optical projection stage. The distinction is essential when using the returned tolerances for prototype planning.

\section{Operating Margin And Recovery Checks}
The operating-margin calculation uses the same finite-length resonators and loss inputs as the resource-controlled comparison. The frequency grid contains 500 logarithmic points below 1500 Hz, 2-Hz steps from 1500 to 5000 Hz, 20-Hz steps above that band, and the 1570-Hz inspiral endpoint. The objective is to maximize $\mathcal G$ subject to $\mathcal V\ge0.93$. The nominal headroom target is imposed before sampling any width errors.

The constrained SLSQP search uses logarithmic widths bounded between 80 and 50000 Hz, return amplitude $0.05\le r\le0.985$, two homodyne angles in $[0.05,\pi-0.05]$, source angle in $[-\pi/2,\pi/2]$ and squeezing from 0 to 17.4 dB. It starts from the saved original design, reducing $r$ first if that adjustment alone can supply headroom. All optical parameters are then optimized together, with 200 iterations allowed and objective tolerance $10^{-8}$. Both reported searches converge. This procedure gives a local constrained optimum.

For the compact first-order family, the parameter order is $(r,\gamma_f/2\pi,\gamma_P/2\pi,\zeta_1,\zeta_2,\alpha,\mathrm{dB})$. The optimized vector is approximately
\begin{equation}
 (0.985,8252.3332,4867.0627,1.5613932,1.5589783,0.00261425,12.438674).
\end{equation}
The input width is derived as $\gamma_i=\gamma_f/\sqrt{1-r^2}$; the three resonators remain 16 m long. For the larger free-width family, the order is the return amplitude, three feedback widths, three input widths, return width, the two homodyne angles, source angle and squeezing strength. With all widths in hertz, the vector is
\begin{align}
 r&=0.985,\nonumber\\
 (\gamma_{f1},\gamma_{f2},\gamma_{f3})/(2\pi)&=(262.25168,262.07049,452.57260),\nonumber\\
 \gamma_P/(2\pi)&=10655.42370,\nonumber\\
 (\gamma_{i1},\gamma_{i2},\gamma_{i3})/(2\pi)&=(1320.09596,8918.87272,50000),\nonumber\\
 (\zeta_1,\zeta_2,\alpha,\mathrm{dB})&=(1.5695075,1.7376164,-0.00151323,11.817109).
\end{align}
Its total cavity length remains 528.82408848 m. Saved machine-precision vectors, rather than rounded printed values, define the calculations. The width ceiling and return-amplitude ceiling remain active constraints.

For every realization, each of the three or seven physical resonator widths is multiplied independently by $\exp(\sigma_wZ_j-\sigma_w^2/2)$. Here $Z_j$ is obtained by applying the standard-normal inverse CDF to a scrambled Sobol sequence. Mean width factor is one. The sequence seed is 20261125 for the compact family and 20261126 for the free-width family, with $2^8$ points. Original and headroom designs use the same draws for a paired comparison. The order of factors is feedback widths, return width, then input widths. For the compact circuit the factors perturb the derived nominal input width independently; the algebraic matching relation therefore need not survive a realization. Optical losses, resonance centers, source settings and homodyne angles remain fixed. Every covariance includes the independent vacuum inputs of the realized lossy network.

The draw fraction is a numerical property of the assigned distribution. Sobol points improve distribution coverage but are not 256 independent hardware experiments; binomial reliability bounds would be inappropriate. The exercise also assumes that a calibrated two-record combiner can be obtained for each realized static network. It does not establish tolerance to untracked or rapid linewidth fluctuations.

\begin{table}[ht]\centering\small
\caption{Headroom designs under assigned width scatter. $G_{.05}$ is the empirical fifth percentile of local precision, and $n_{\rm pass}$ counts realizations with $\mathcal V\ge0.90$ among 256 points.}
\begin{tabular}{lrrrr}\toprule
Circuit & $\sigma_w$ & $G_{.05}$ & $\min\mathcal V$ & $n_{\rm pass}$\\\midrule
Three cavities &0.02&1.270&0.9276&256\\
Seven cavities&0.01&4.122&\multicolumn{1}{c}{---}&256\\
Seven cavities&0.02&3.800&0.9177&256\\
Seven cavities&0.05&2.630&0.8842&252\\\bottomrule
\end{tabular}
\end{table}
The complete four-scatter, two-family, two-design set contains 4096 realized spectra evaluations. Both nominal vectors and the sampled quantiles are retained for comparison.

Separate 0.5-Hz and 0.25-Hz kilohertz grids give large-design gains 4.250773 and 4.251014, a fractional difference $5.7\times10^{-5}$. Their volume values are 0.93000108 and 0.93000127. The compact gains are 1.28281485 and 1.28281706. These checks use a grid different from the optimization grid.

The recovery calculation performs 400 stationary Gaussian-noise recoveries for the reference and each headroom spectrum. The injected amplitude is fixed by reference SNR 20. A coarse data-defined template bank initializes a bounded likelihood fit to frequency and logarithmic decay time; two real amplitude components are profiled analytically. An L-BFGS-B termination failure triggers SLSQP at the returned point, and the fallback is accepted only if it converges without worsening the objective by more than $10^{-8}$. All 1200 final fits converge. Common standardized noise draws permit paired comparisons; realizations within each configuration are independent. All trial-level results are retained.

The frequency-scatter values and joint local coverage are reported in the main text. Coverage is assessed with the fitted two-parameter Fisher matrix and the $\chi^2_2$ 95th percentile. It is a local Wald diagnostic, not a Bayesian credible region. The observed coverage is 92.8--93.3\%; 400 trials cannot establish a small coverage error precisely. All recoveries use the injected single-mode waveform family. The separate missing-mode experiment remains necessary to expose waveform bias.

\section{Additional Diagnostics Of The Original Cubic Design}
The remaining supplementary figures describe the original $\mathcal V\simeq0.90$ designs, not the reoptimized $\mathcal V\simeq0.93$ points. The cubic example gives $\mathcal G=2.222$ in the pole model and approximately 2.220 after finite-length refinement. Its settings are $r=0.985$, feedback width $1601.923$ Hz, return width $3375.149$ Hz, common homodyne angle $1.563846$ rad, source angle $-0.0003221$ rad and source strength $12.29737$ dB. Each resonator has loss half-width 3 Hz, corresponding to 75.55 m at 19-ppm round-trip loss.
\begin{figure}[tb]
    \centering
    \includegraphics[width=.98\textwidth,height=.75\textheight,keepaspectratio]{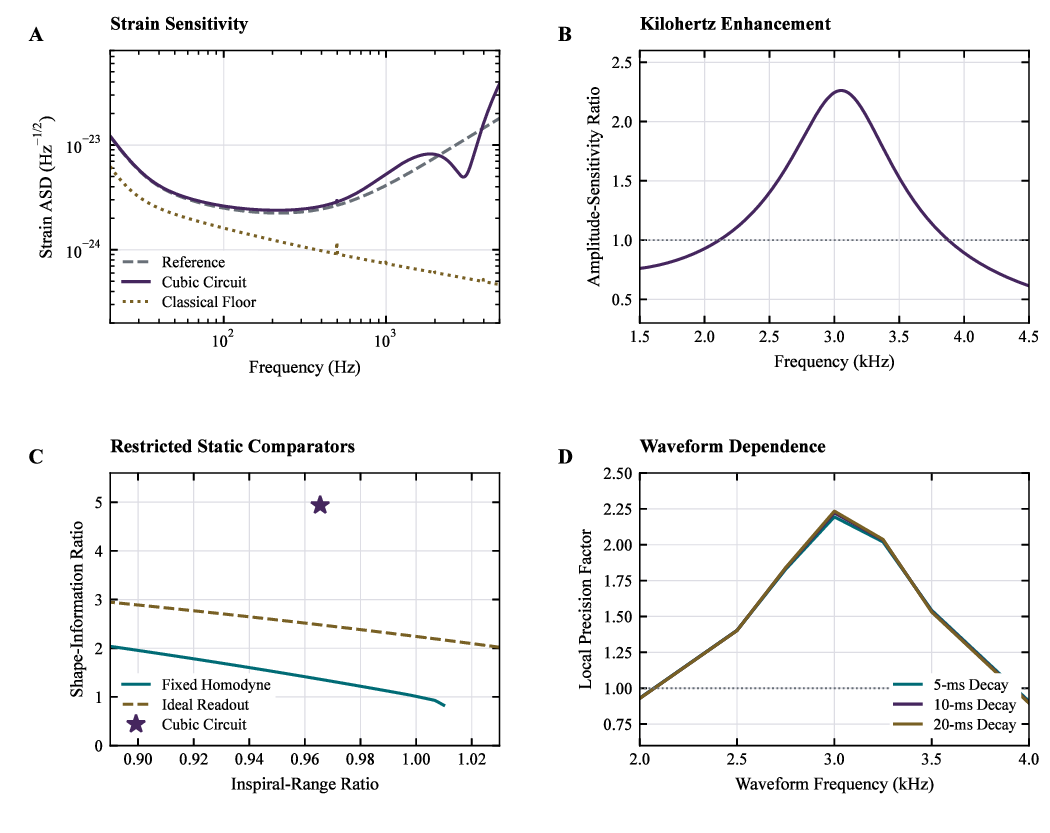}
    \caption{\textbf{Original Cubic Circuit.} (A) Total strain spectra and the shared classical floor. (B) Amplitude-sensitivity ratio; values below one indicate degraded sensitivity. (C) Shape-information ratio compared with the upper envelopes constructed from the sampled static optical families. The star denotes the cubic design. (D) Local precision factor for three waveform decay times, with the optics fixed across frequencies. The ideal-frequency-dependent readout envelope is restricted to the sampled family.}
    \label{fig:oldperformance}
\end{figure}
\begin{figure}[tb]
    \centering
    \includegraphics[width=.98\textwidth,height=.75\textheight,keepaspectratio]{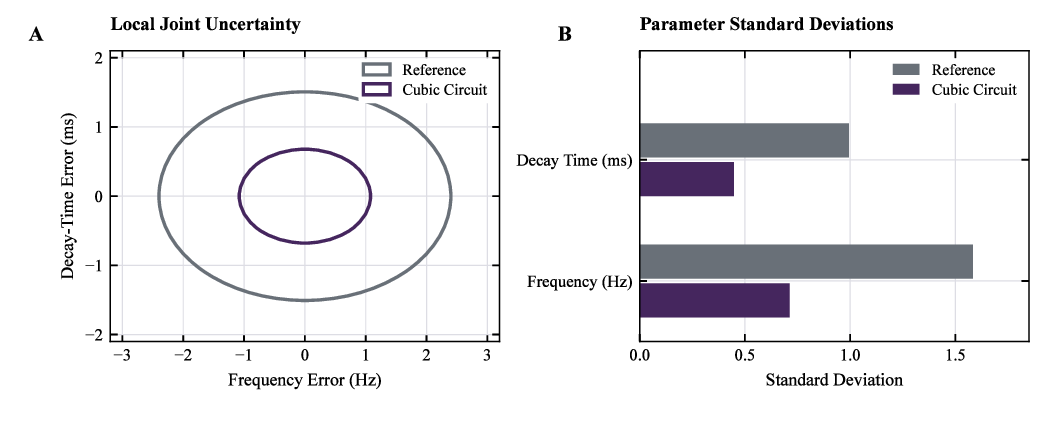}
    \caption{\textbf{Original Cubic Waveform Example.} (A) Local Gaussian 68\% joint uncertainty contours for frequency and decay time. (B) The corresponding parameter standard deviations, in the units specified beside each pair of bars. The injected strain amplitude is common to both configurations: reference signal-to-noise ratio 20 and proposal signal-to-noise ratio 44.50. The contours are local approximations, not posterior samples.}
    \label{fig:oldobservables}
\end{figure}
\begin{figure}[tb]
    \centering
    \includegraphics[width=.98\textwidth,height=.75\textheight,keepaspectratio]{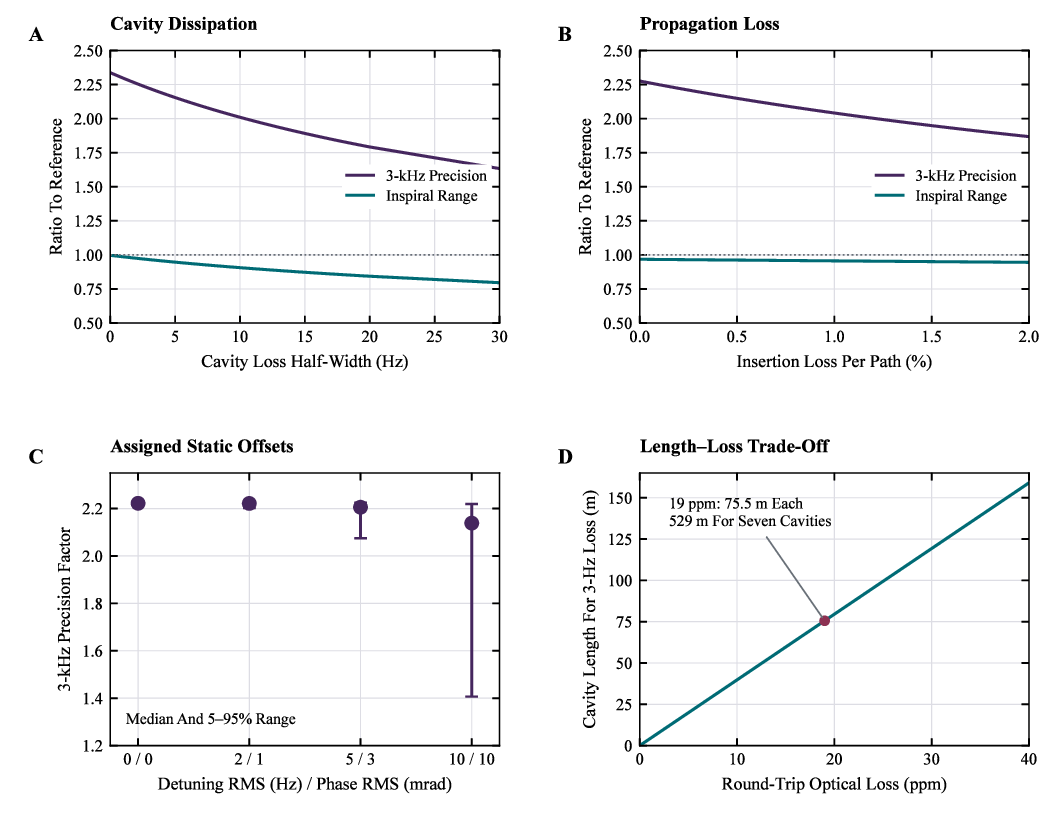}
    \caption{\textbf{Original Cubic Loss And Static-Offset Scans.} (A) Cavity dissipation and (B) propagation loss reduce the precision factor and inspiral range. The dotted horizontal line marks the reference. (C) Points show medians and bars the fifth to ninety-fifth percentiles of 48 assigned quasistatic realizations per nonzero setting, with recalibrated digital weights. (D) Length required to keep the loss half-width at 3 Hz for a specified round-trip loss. The marked 19-ppm example requires 75.5 m per resonator. These scans do not measure dynamic lock noise.}
    \label{fig:oldrequirements}
\end{figure}

\clearpage

The original-design recovery, displacement and omitted-mode tests are presented in main-text Fig.~5, and the readout comparison in main-text Fig.~4.

\section{Waveform Bandwidth At The Original Constraint}
\begin{figure}[tb]
    \centering
    \includegraphics[width=.98\textwidth,height=.75\textheight,keepaspectratio]{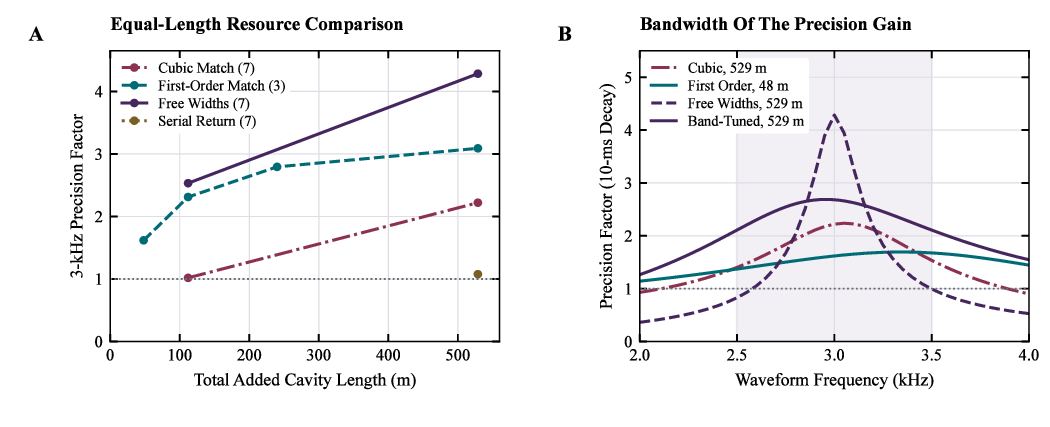}
    \caption{\textbf{Original Resource And Bandwidth Comparison.} (A) Precision factors at the original inspiral-volume requirement. (B) Waveform-frequency dependence of nominal and separately band-optimized designs. Shading marks 2.5--3.5 kHz. Lines are computed waveform tests, not measured astrophysical yields.}
    \label{fig:bandwidth}
\end{figure}

Figure~\ref{fig:bandwidth} retains the original resource and waveform-band comparison. The single-waveform and separately band-optimized curves use $\mathcal V\geq0.9001$; they do not describe the $0.93$ margin designs in main-text Figs. 2 and 3. The waveform decay time in panel B is 10 ms. The section on the band objective and independent waveform grid gives the independent frequency grid and the results for the additional 5- and 20-ms decays.

\section{Target-Optimized References And Conditional Output Information}\label{sec:targetreference}
The comparison in main-text Table~I uses the same historical plant, fixed 300-m source filter, generated-squeezing cap of 17.4 dB, source injection loss, detection efficiency and classical floor as the optical-resource calculation. A no-return reference with constant homodyne angle varies $(\zeta,\alpha,s_{\rm dB})$ within $(0.05,\pi-0.05)$, $(-\pi/2,\pi/2)$ and $(0,17.4)$. It maximizes the smallest shape-information eigenvalue relative to the original inspiral reference, subject to $\mathcal V\geq0.93$. Eight initial settings are retained, including the original reference and seven deterministic pseudo-random starts. A constrained sequential quadratic optimization uses at most 180 iterations and objective tolerance $10^{-10}$.

For the relaxed reference, let $N(f)$ and $Q(f)=\mathrm{Re}[\boldsymbol H(f)\boldsymbol H(f)^\dagger]$ be the real quadrature noise and signal matrices after including detection efficiency. The largest generalized eigenvalue of $(Q,N)$ is the best signal-to-noise ratio for a real homodyne direction at that frequency. Its inverse, plus the common strain-referred classical floor, gives the relaxed spectrum. The input squeeze angle and strength remain global parameters. The construction grants independent frequency-dependent readout angles without charging optical implementation loss; it is not a universal quantum bound.

The optimization grid has 500 logarithmic points from 20 to 1500 Hz, 2-Hz spacing from 1500 to 5000 Hz, 20-Hz spacing above that band and the inspiral endpoint. Final comparisons use 0.25-Hz spacing in the target band. Successful feasible starts are compared by their objective, and all start parameters and termination states are retained. The selected fixed-angle reference is $(1.56760337,0.0026854615,15.4898250)$; the relaxed reference is $(\alpha,s_{\rm dB})=(-0.0001921772,15.6852639)$. Their fine-grid volume proxies are approximately 0.93000 and 1.06582. The proposal parameters are not refitted for this comparison.

For each proposal, the generalized eigenvalue is recomputed against the newly optimized reference Fisher matrix. The seven-cavity minimum precision ratios are 4.0953405 and 4.0947905; the three-cavity ratios are 1.2358398 and 1.2356739. Ratios of previously computed scalar gains would not, in general, give this matrix comparison. The searches are finite multistart optimizations within the specified fixed-input-filter families; they do not prove global optimality over all sensor architectures.

To verify the conditional-information identity, subtract $(N_{21}/N_{11})y_1$ from the second current. The transformed covariance is diagonal, with entries $N_{11}$ and $N_{22}-|N_{21}|^2/N_{11}$; its response is $(d_1,d_2-N_{21}d_1/N_{11})$. Invertible processing preserves the full current likelihood and gives main-text Eq.~(5). Direct and conditional forms agree to $1.2\times10^{-15}$ relative error on the fine grid for both margin designs. This numerical identity check does not assume that two independent squeezed sources are available.

\par\noindent References cited here are listed in the main manuscript, with the same numbering.